# When does a Cu–Zr glass start to remember its cooling rate? A temperature-resolved machine-learning test

Prashil S. Joshi[*]

*Department of Materials Engineering, Indian Institute of Science, Bengaluru 560012, India*

[*] Corresponding author. E-mail address: prashiljoshi@iisc.ac.in

## Abstract

Molecular-dynamics (MD) glasses retain structural signatures of their cooling histories, yet structure-based machine-learning models often treat atomic configurations primarily as representations of temperature. This study investigates when Cu–Zr local structures begin to encode cooling-rate information during cooling and identifies the structural motifs associated with this memory. Using a public dataset of Voronoi-motif populations from 21 MD trajectories spanning ($Cu_{20}Zr_{80}$ to $Cu_{80}Zr_{20}$, $10^{9}$–$10^{12}$ K $s^{-1}$), CPU-based classifiers distinguish adjacent cooling rates from individual snapshots within 50-K temperature windows using temperature-blocked cross-validation and permutation testing. Above 1000 K, cooling-rate information is not detectable (mean balanced accuracy = 0.48), whereas structural memory emerges sharply between approximately 680 and 860 K. For Cu contents ≤36 at.%, memory onset occurs within 40 K of the coverage kink of the faster-cooled trajectory (approximately 65 K under buffered cross-validation). In contrast, for $Cu_{64}Zr_{36}$ the onset occurs 138–179 K above the coverage kink; a classifier-independent comparison confirms that coverage itself diverges between cooling rates approximately 166 K above this kink. Five-fold-rich motifs exhibit the earliest divergence across all compositions, while full icosahedra carry the strongest memory signal in Cu-rich glasses. Three-rate comparisons further reveal systematic cooling-rate ordering in $Cu_{64}Zr_{36}$ and $Cu_{80}Zr_{20}$ but not in Zr-rich glasses. The onset trends remain robust to buffered cross-validation and false-discovery-rate correction, while run- and composition-level holdout substantially increases temperature-regression errors compared with snapshot-level splitting. Although these findings establish composition-dependent structural signatures of cooling history within the available trajectories, independent replica simulations are required to establish their reproducibility.

# 1. Introduction

Metallic glasses combine high strength and large elastic limits with the formability of a liquid, and bulk metallic glasses can be cast in sections several millimetres thick [1–3]. Binary Cu–Zr is the prototypical system: it forms bulk glasses near $Cu_{64}Zr_{36}$ [4,5], its structure–property relationships have been mapped in detail [6], and it is the workhorse of molecular-dynamics (MD) studies of metallic-glass structure [7,8].

Metallic glasses lack long-range order, yet their local structure is far from random. Frank proposed that icosahedral clusters, which are locally dense but cannot fill space, explain why metallic liquids can be deeply supercooled [9]. Voronoi tessellation, an early tool for analysing dense random packings [10], became the standard way to classify the coordination polyhedra of metallic glasses, whose structure is built from solute-centred clusters [11,12]. In Cu–Zr, Cu-centred full icosahedra (FI, Voronoi index $\langle 0,0,12,0,0 \rangle$) and related near-icosahedral polyhedra dominate the short-range order of Cu-rich glasses and supercooled liquids [6,8]. Their population grows on cooling and is linked to slow dynamics and mechanical stability [7], atoms with high local five-fold symmetry undergo smaller non-affine displacements during deformation [13], and five-fold local symmetry rises steeply in the supercooled liquid in step with the viscosity [14]. Local structure is therefore a natural place to look for the imprint of how a glass was made.

That imprint exists because a glass is a liquid that fell out of equilibrium on cooling [15,16]. The temperature at which its structure freezes, the fictive temperature, rises with cooling rate [17], so glasses made at different rates differ in structure and properties, and later thermal or mechanical treatment can move a glass across a wide range of energy states [18]. MD cooling rates ($10^{9}$–$10^{12}$ K $s^{-1}$) exceed experimental ones by many orders of magnitude, and in simulations the cooling rate strongly affects the structure of the resulting glass [19]. In MD of $Cu_{64.5}Zr_{35.5}$, for example, medium-range order develops differently at different cooling rates [20], and slower cooling raises the abundance of icosahedral-like clusters [21]. Every MD-derived structural dataset therefore carries a cooling history alongside its temperature.

Machine learning (ML) is now a standard way to read such structure [22]. Learned structural descriptors identify flow defects and predict local rearrangements and relaxation in glassy liquids [23–25], and transferable models link local structure to plastic heterogeneity in metallic glasses [26,27]. ML models have also been trained to predict the critical cooling rate for glass formation from composition [28]. For Cu–Zr, a series of studies has used large MD datasets to uncover vacancy-like motifs [29], to identify glassy states with graph convolutional networks [30], to regress temperature from the populations of 40 Voronoi motifs [31], and to measure the volume needed to identify thermal history with graph neural networks (GNNs) [32]. The temperature-regression study reported an error of 19.9 K over 50–2000 K. It attributed much of the residual to a quench-rate signal, arguing that at any fixed temperature the four cooling rates give four structurally distinguishable states [31]. The graph models identified the cooling history of $Cu_{64}Zr_{36}$ glasses at 50 K with 81% accuracy for 686-atom cells [30] and 99.8% for 5488-atom cells [32], using full atomic configurations; training took 2–70 GPU hours per 100 epochs in ref. [30].

Two questions remain open. First, at what temperature on cooling does local structure begin to record the cooling rate, and how does that temperature depend on composition? Four distinguishable states cannot exist in the equilibrium liquid, whose structure depends on temperature and not on history [15]. Second, which motifs carry the record, and do they carry it the same way at every composition? Answering both needs an evaluation that respects how MD data are generated. Snapshots saved along one cooling run share its history, so random splits leak information between training and test sets and inflate apparent accuracy [33,34]. In materials discovery, random cross-validation likewise overstates how well models extrapolate to unseen chemistries [35,36]. In the public dataset of [31], the file identifier used as the grouping key is unique to each snapshot, so grouping by it is equivalent to a random split.

In the present study we treat cooling-rate memory as a temperature-resolved two-sample problem: if a classifier can tell samples from two distributions apart better than chance, the distributions differ [37,38]. Within narrow temperature windows, classifiers try to tell single snapshots from two adjacent cooling rates apart, and permutation tests decide whether they beat chance [39]. From the accuracy curves we extract a memory-onset temperature for each composition and pair of rates, and compare it with a structural kink temperature of each run. Because every cooling rate is represented by a single run, we then test whether the structural differences are ordered by cooling rate across three-rate ladders, locate where individual descriptors first diverge without any classifier, and check the results against temporal correlation, the design of the cross-validation and multiple testing. These questions and tests differ from the temperature regression and feature attribution performed on the same dataset in ref. [31] (Section 4.1). The 21 MD runs, recovered from the dataset's folder structure, are the unit of validation throughout. All models are classical machine-learning models, the main one is linear, and the whole analysis runs in minutes on an ordinary CPU.

Further the emergence, structural origin and reliability of cooling-rate memory are discussed. Section 3 first establishes the dataset and its trajectory-level characteristics, before examining the temperature-dependent evolution of local structural descriptors and identifying the onset of cooling-rate distinguishability. The relationship between this onset and the structural coverage kink is then investigated, followed by an analysis of the motifs responsible for the observed memory, the systematic ordering of structures across three cooling rates, and the direct divergence of individual descriptors. Additional analyses assess the sensitivity of these findings to temporal correlations, validation strategy and multiple testing. Finally, Section 4 places the results in the context of previous studies, discusses their implications for structure-based modelling, and addresses the limitations of the present work.

## 2. Data and methods

### *2.1. Dataset and run identity*

We use the public dataset of ref. [31], which lists the counts of the 100 most frequent Voronoi indices for 17,180 configurations, with their temperature, composition and cooling rate. The configurations come from MD simulations [29] of ten $Cu_xZr_{100-x}$ alloys (x = 20, 30, 36, 40, 44, 50, 56, 60, 64, 80) in cells of 21,296 atoms, run in LAMMPS [40] with an embedded-atom-method potential for Cu–Zr. Each alloy was equilibrated at 2000 K and quenched to 50 K at constant rates between $10^9$ and $10^{12}$ K $s^{-1}$ at zero pressure; Voronoi indices were computed with OVITO [41]. The dataset comprises 21 distinct MD trajectories, which were grouped according to alloy composition and cooling rate. The temporal ordering of configurations within each trajectory was established using their simulation-step information. The reported temperature corresponds to the instantaneous kinetic temperature, which fluctuates around the nominal linear cooling schedule by approximately 0.6% (one standard deviation) in most runs, consistent with thermal fluctuations in a system containing 21,296 atoms (Note S10). Five compositions ((x) = 20, 36, 50, 64 and 80) were simulated at two or more cooling rates (Fig. 1; Table S1). Below, Zr-rich alloys refer to (x) = 20 and 36, whereas Cu-rich alloys refer to (x) = 50, 64 and 80.

### *2.2. Structural features*

Each snapshot is described by 41 features: the shares, in % of all atoms, of the 40 motifs with the highest mean prevalence, and the coverage, defined as the share of atoms whose Voronoi index is one of the 100 tabulated motifs. A Voronoi index $\langle n_3,n_4,n_5,n_6,n_7 \rangle$ counts the faces of an atom's Voronoi polyhedron that have three to seven edges [10]; $n_8$ and $n_9$ are zero for all 40 motifs and are omitted, and the FI is $\langle 0,0,12,0,0 \rangle$. The five-fold face fraction $f_5 = n_5/\Sigma_k n_k$ characterises how icosahedral a polyhedron is. Motif populations are expressed relative to the total number of atoms rather than renormalised over the tabulated motifs. This distinction is important because the coverage decreases from 89.9% to 50.6% with increasing temperature (Spearman ($\rho = -0.975$)) renormalisation would introduce a temperature-dependent denominator and artificially alter the apparent temperature dependence of individual motif populations.

### *2.3. Temperature-resolved classifier test*

For every composition, each of the eleven pairs of neighboring cooling rates was compared across 50-K temperature intervals. A window was retained when every rate contributed at least 10 snapshots across no fewer than three 10-K sub-blocks. $Cu_{80}Zr_{20}$ at $10^{11}/10^{12}$ K $s^{-1}$ showed no such window, as its $10^{12}$ K $s^{-1}$ run contains just 97 snapshots; ten pairs and 312 windows remained. For every window, an L2-regularised logistic model ($C = 0.1$, standardised features) predicted the cooling-rate label from individual snapshots. Cross-validation excluded one 10-K sub-block per fold, ensuring each test block contains both rates at matched temperature and adjacent snapshots never appear on opposite sides. We present balanced accuracy and the mutual information, measured in bits, between the true and predicted labels. Significance was evaluated using 200 label permutations for each window at $\alpha = 0.01$ [39]; Section 2.8 describes a repetition with 2000 permutations and false-discovery-rate control. Random forests [42], histogram gradient boosting [43], a one-hidden-layer neural network, and logistic regression with 25-K and 100-K windows served as robustness checks (Note S3).

### *2.4. Memory-onset and structural kink temperatures*

Balanced accuracy A versus window temperature T was fitted with a logistic step from chance in the liquid to a plateau $A_g$ in the glass:

$$A(T) = 0.5 + \frac{A_g - 0.5}{1 + exp\left(\frac{T - T_{on}}{w}\right)} \tag{1}$$

The midpoint ($T_{on}$) marks the temperature at which memory begins, with a 95% confidence interval (CI) based on 1000 bootstrap resamples of the windows, while w determines the step width. Memory is detected when one or more of the three coldest windows achieves 0.75 accuracy; an onset less than one window width above the coldest sampled window is reported as a bound. A model-independent test is the permutation threshold, the warmest window beneath which all windows are significant. As each run’s glass-transition marker, coverage from 300 to 1400 K was fitted using a continuous, two-segment line[44]. Its breakpoint is the kink temperature $T_k$, with a 95% CI from a moving-block bootstrap of residuals [45] (blocks of 25 snapshots, 200 resamples). Runs whose scatter about the fit exceeds 2.5 times the median of all runs are flagged (Note S5).

### *2.5. Memory map and temperature signal*

For the $10^{10}/10^{11}$ K $s^{-1}$ pair, the memory signal of a feature is its standardised mean difference (SMD) between glassy snapshots ($T < 500$ K) of the faster and the slower run: the difference of means divided by the pooled standard deviation [46]. Its temperature signal is the magnitude of its slope versus T in the equilibrium liquid of the slower run, from 100 K above the onset to 1500 K, per 100 K and in units of the residual standard deviation. Features with $|SMD| \geq 1$ are called memory carriers.

### *2.6. Rate-ladder test*

For the four compositions simulated at three rates ($Cu_{20}Zr_{80}$ and $Cu_{80}Zr_{20}$ at $10^{10}–10^{12}$ K $s^{-1}$; $Cu_{36}Zr_{64}$ and $Cu_{64}Zr_{36}$ at $10^{9}–10^{11}$ K $s^{-1}$), we tested whether the structural differences between runs are ordered by cooling rate. In each 50-K window, every feature was detrended linearly in temperature and divided by its pooled within-run standard deviation, and the mean vectors $\bar{x}_1$, $\bar{x}_2$ and $\bar{x}_3$ of the slowest, middle and fastest runs were formed. The fastest run was projected onto the axis from the slowest to the middle run, and the slowest run onto the axis from the middle to the fastest run:

$$p_{fwd} = \frac{(\bar{x}_3 - \bar{x}_1) \cdot (\bar{x}_2 - \bar{x}_1)}{\|\bar{x}_2 - \bar{x}_1\|^2}, \quad p_{bwd} = \frac{(\bar{x}_1 - \bar{x}_2) \cdot (\bar{x}_3 - \bar{x}_2)}{\|\bar{x}_3 - \bar{x}_2\|^2} \tag{2}$$

On each axis, 0 marks the slower and 1 the faster training run. Independent run-to-run scatter of equal size in every run places the unseen run near 0.5, whereas a structural change of the same size for every decade of cooling rate places it at 2 (unseen faster run) or −1 (unseen slower run). The alignment of the two rate steps and the rate-alignment index are

$$\cos\theta = \frac{(\bar{x}_2 - \bar{x}_1) \cdot (\bar{x}_3 - \bar{x}_2)}{\|\bar{x}_2 - \bar{x}_1\| \, \|\bar{x}_3 - \bar{x}_2\|}, \quad RAI = \frac{1 + 2\cos\theta}{3} \tag{3}$$

The step-alignment cosine is −0.5 for pure scatter and approaches 1 when both steps share one direction. The RAI equals the share of the squared difference between neighbouring rates that is systematic only if run-to-run scatter is equal and independent in every run and each decade adds the same structural step; it is used here as an index, not as a variance decomposition. Because the $Cu_{80}Zr_{20}$ run at $10^{12}$ K $s^{-1}$ is sampled every 21 K, its windows are 100 K wide and stepped by 50 K, and the two denser runs were thinned to the snapshots nearest its temperatures. Intervals are the 2.5–97.5 percentiles of 200 bootstrap resamples of 10-K blocks within each run; they reflect snapshot sampling, not run-to-run variation (Note S8).

### *2.7. Classifier-free divergence temperatures*

For the $10^{10}$ and $10^{11}$ K $s^{-1}$ runs for each multi-rate composition, all features were averaged within 10-K bins, and the difference between bin means ($10^{11}$ minus $10^{10}$ K $s^{-1}$) was smoothed across three bins. Its noise level was defined as the robust standard deviation of the smoothed difference in the hot liquid (bins exceeding 1100 K), then adjusted at each temperature using the feature’s local within-run spread; its sign was selected to make the glass difference positive. Beginning with the 490–500 K bin and proceeding to higher temperatures, the divergence temperature $T_{div}$ is the midpoint of the final bin before two successive bins lie within three noise levels. $T_{div}$ was assessed for memory carriers and coverage, with 95% intervals derived from 200 bootstrap resamples of snapshots within bins (Note S9).

### *2.8. Robustness checks*

Using the restored time order, the lag-1 autocorrelation of temperature-detrended feature fluctuations between consecutive saved snapshots was computed in 50-K windows. Glass-state SMDs were bootstrapped by resampling whole 50-K temperature blocks, the same blocks for both runs [45]. The classifier test was repeated with buffered cross-validation, in which the two 10-K blocks adjacent to a test block are also left out of training [33], and with 2000 label permutations per window followed by Benjamini–Hochberg control of the false-discovery rate across all 312 windows [47]. The permutations used exact, vectorised fits of the same logistic regression, which reproduced the scikit-learn balanced accuracies in all 312 windows (Note S10).

### *2.9. Regression tests*

To test whether the memory is transferable, $\log_{10} q$ was regressed from single glassy snapshots (2501 snapshots from 14 runs at $T < 500$ K) using the 41 features, Cu content and temperature. Gradient boosting [43], a neural network with two hidden layers and ridge regression were validated leave-one-run-out and leave-one-composition-out, and compared with a constant guess equal to the mean $\log_{10} q$ of the training snapshots (Note S7). The same three model types regressed temperature from the 42-feature descriptor of ref. [31] (40 renormalised motif fractions, Cu content and $\log_{10} q$) under four splitting protocols: random five-fold, five-fold grouped by run, leave-one-run-out and leave-one-composition-out (Note S2).

## 3. Results and discussion

### *3.1. MD dataset distribution and temperature coverage*

The dataset comprises 17,180 atomic configurations obtained from 21 MD cooling trajectories, covering ten Cu–Zr compositions (x = 20–80 at.% Cu) and cooling rates from $10^{9}$ to $10^{12}$ K $s^{-1}$ (Fig. 1). Figure 1(a) summarises the number of configurations available for each composition–cooling-rate combination, whereas Fig. 1(b) illustrates the temperature intervals sampled by individual trajectories. Most simulations contain 773–976 configurations, but the sampling is not uniform across compositions and cooling rates (Table S1): the simulations performed at $10^{9}$ K $s^{-1}$ contain fewer configurations (300–729), and the $Cu_{80}Zr_{20}$ simulation at $10^{12}$ K $s^{-1}$ contains only 97, spaced about 21 K apart. Only five compositions ($Cu_{20}Zr_{80}$, $Cu_{36}Zr_{64}$, $Cu_{50}Zr_{50}$, $Cu_{64}Zr_{36}$ and $Cu_{80}Zr_{20}$) are represented by multiple cooling rates, and these define the compositions available for a systematic investigation of cooling-history effects.

The temperature coverage of individual trajectories imposes further constraints (Fig. 1b). While most simulations span approximately 2000 to 50 K, several slower-cooled trajectories are incomplete. The $Cu_{20}Zr_{80}$ simulation at $10^{9}$ K $s^{-1}$ terminates at approximately 649 K, the corresponding $Cu_{50}Zr_{50}$ trajectory covers only 893–1506 K and never reaches the glassy regime considered here ($T < 500$ K), and the $Cu_{64}Zr_{36}$ simulation at $10^{9}$ K $s^{-1}$ has a gap of approximately 301 K between 421 and 722 K and only 23 configurations below 500 K. These gaps, together with the sparse sampling of the $Cu_{80}Zr_{20}$ trajectory at $10^{12}$ K $s^{-1}$, reduce the number of cooling-rate pairs and temperature windows that can be compared reliably.

An important consideration in analysing this dataset is the distinction between the number of available configurations and the number of independent simulation trajectories. All configurations of a given MD run share its cooling history and, below the glass transition, its frozen-in structure. Treating individual snapshots as independent observations during data partitioning would therefore place configurations of the same run on both sides of a training–test split, introducing information leakage and overestimating model performance [33,34]. To address this issue, the identity of each trajectory was reconstructed from the directory structure, and the MD run was retained as the grouping unit in all validation procedures. Within a run, the fluctuations of consecutive saved configurations are only weakly correlated (Section 3.8); it is the shared history, rather than short-range temporal correlation, that makes the run the unit of replication. Because each composition–cooling-rate condition is represented by a single trajectory, the observed structural differences cannot be fully separated from trajectory-specific fluctuations, and the cooling-rate signatures below are interpreted with this limitation in mind.

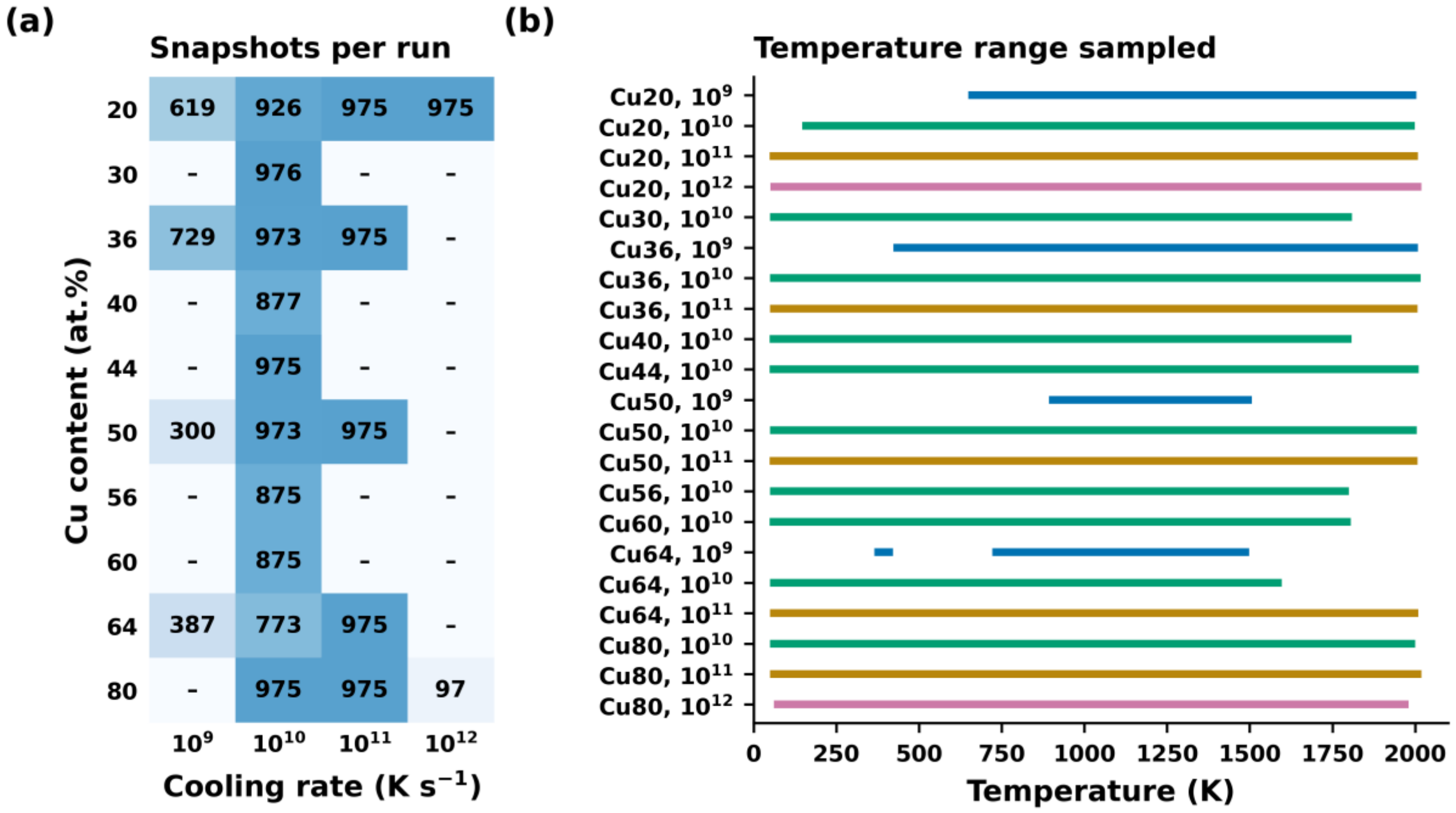

**Fig. 1.** MD runs analysed. (a) Number of snapshots for each Cu content and cooling rate (–: not simulated). (b) Temperature range sampled by each run; gaps wider than 50 K are left open. Runs that stop above 500 K or have gaps wider than 100 K ($Cu_{20}Zr_{80}$, $Cu_{50}Zr_{50}$ and $Cu_{64}Zr_{36}$ at $10^{9}$ K $s^{-1}$) limit the rate pairs that can be compared in the glass. All snapshots of a run share its cooling history, so the run is the unit of replication throughout.

### *3.2. Temperature-dependent evolution of local structural descriptors*

Figure 2 follows selected Voronoi descriptors through cooling for the five compositions simulated at multiple cooling rates: the population of full icosahedra (FI), ⟨0,0,12,0,0⟩, the population of ⟨1,0,9,3,0⟩ polyhedra, and the coverage of the 100 most frequent motifs (Section 2.2), each averaged within 10-K temperature intervals for each MD trajectory.

**Evolution of full icosahedral ordering.** Figure 2(a) reveals a pronounced compositional dependence of full icosahedral ordering. In all five compositions the FI population increases as the temperature decreases, but the magnitude of this increase varies considerably with Cu content. In the Zr-rich compositions, $Cu_{20}Zr_{80}$ and $Cu_{36}Zr_{64}$, the FI population remains low, reaching approximately 0.7% and 1.4–1.5%, respectively, in the glassy regime ($T < 500$ K).

$Cu_{50}Zr_{50}$ and $Cu_{80}Zr_{20}$ reach approximately 4.5–4.9% and 12–16%, and $Cu_{64}Zr_{36}$ the largest values, approximately 11–20%, so the contribution of full icosahedral environments to the local structure depends strongly on composition. The FI profiles of different cooling rates remain comparatively close in $Cu_{20}Zr_{80}$ and $Cu_{36}Zr_{64}$, indicating a weak cooling-rate dependence of this descriptor, but separate in the Cu-rich compositions. At $Cu_{64}Zr_{36}$, the FI population decreases from approximately 19.7% to 14.9% and 11.3% as the cooling rate increases from $10^{9}$ to $10^{10}$ and $10^{11}$ K $s^{-1}$, respectively (the $10^{9}$ K $s^{-1}$ value rests on 23 glassy snapshots). At $Cu_{80}Zr_{20}$ it decreases from approximately 16.2% to 13.7% and 12.0% over $10^{10}$–$10^{12}$ K $s^{-1}$. Faster cooling is therefore associated with fewer full icosahedra in these Cu-rich glasses.

This behaviour can be interpreted in terms of the time available for structural rearrangement. Slower cooling gives atoms longer to reorganise into locally favoured configurations, whereas rapid cooling leaves a glass whose local structure is closer to that of the higher-temperature liquid. The reduced FI population after faster cooling is therefore consistent with a higher fictive temperature [17] and with MD of $Cu_{64.5}Zr_{35.5}$ in which slower cooling increased the abundance of icosahedral-like clusters [21]. Icosahedral ordering thus provides a particularly sensitive structural signature of thermal history in $Cu_{64}Zr_{36}$ and $Cu_{80}Zr_{20}$, although the FI population alone does not establish the relaxation kinetics or lifetime of individual icosahedral clusters.

**Evolution of the ⟨1,0,9,3,0⟩ polyhedral population.** Unlike the generally increasing FI population, the ⟨1,0,9,3,0⟩ motif has a non-monotonic temperature dependence for $x \geq 36$ (Fig. 2b). Its population rises on cooling, reaches a maximum in the supercooled liquid and subsequently decreases as the system approaches the glassy state; in the $10^{10}$ K $s^{-1}$ runs the maximum lies at about 675–825 K and grows from 0.48% at $Cu_{36}Zr_{64}$ to 3.2% at $Cu_{80}Zr_{20}$. At $Cu_{20}Zr_{80}$ the population rises on cooling and then remains nearly constant at about 0.5%. Its cooling-rate dependence is not consistent across compositions either: in the glass, faster cooling ($10^{10}$ to $10^{11}$ K $s^{-1}$) reduces its population in $Cu_{20}Zr_{80}$, $Cu_{50}Zr_{50}$ (from approximately 0.77% to 0.67%), $Cu_{64}Zr_{36}$ (from 1.90% to 1.70%) and $Cu_{80}Zr_{20}$, but increases it in $Cu_{36}Zr_{64}$. The ⟨1,0,9,3,0⟩ environment is therefore not a universal indicator of cooling history; its contribution depends on the composition-specific redistribution of local environments during vitrification.

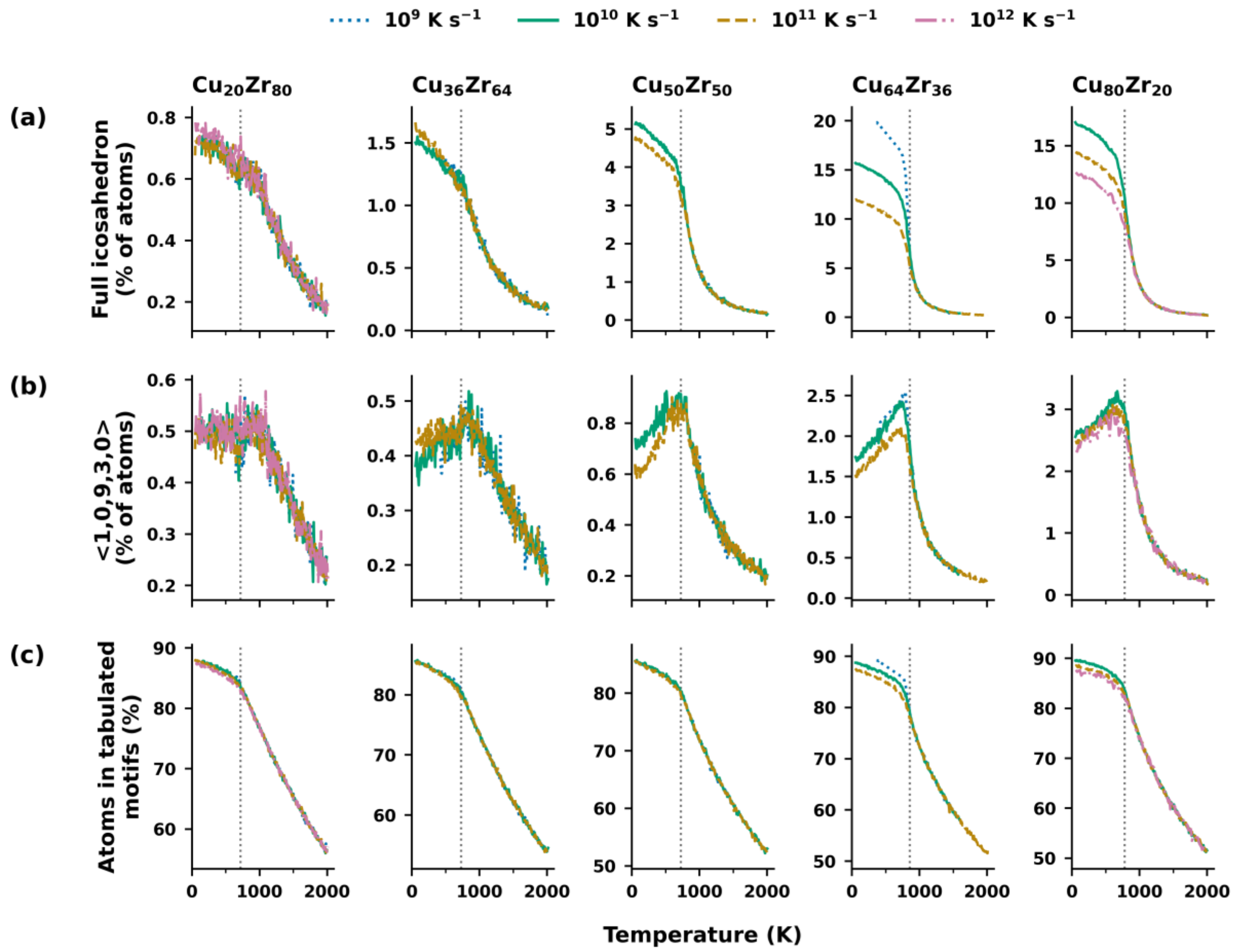

**Fig. 2.** Structural signals versus temperature at each cooling rate, for the five compositions simulated at several rates. (a) Share of atoms in full icosahedra ⟨0,0,12,0,0⟩. (b) Share of atoms in ⟨1,0,9,3,0⟩ polyhedra. (c) Coverage: share of atoms whose Voronoi index is one of the 100 tabulated motifs. Lines are means over 10-K temperature bins of one run per cooling rate. Dotted vertical lines mark the memory-onset temperature for $10^{10}/10^{11}$ K s$^{-1}$ (Fig. 3). Vertical scales differ between panels.

**Temperature dependence of structural coverage.** Coverage, the fraction of atoms whose Voronoi indices belong to the 100 most frequent motifs, shows a more systematic temperature dependence than the individual motifs (Fig. 2c). It decreases progressively with increasing temperature, reflecting the growing diversity of local environments in the hot liquid, and increases on cooling as the frequently occurring environments become more populated. The coverage profiles of different cooling rates remain comparatively close over much of the temperature range, particularly for $Cu_{50}Zr_{50}$ and $Cu_{64}Zr_{36}$, even where the FI populations separate appreciably: at $Cu_{64}Zr_{36}$ the glassy coverage of the $10^{10}$ and $10^{11}$ K s$^{-1}$ trajectories is approximately 87.7% and 86.3%. The abundance of specific local environments can therefore change without a comparable change in the overall fraction of atoms belonging to the common motifs.

The coverage profiles also exhibit a change in slope between the higher-temperature liquid and lower-temperature glassy regimes: the steep decrease of coverage at elevated temperatures becomes weaker as the system is cooled. This change in slope provides a structural marker from which a characteristic kink temperature can be estimated, as examined quantitatively in Section 3.4 (Fig. A.1). However, this descriptor is an indirect structural measure rather than a direct thermodynamic determination of the glass-transition temperature.

**Relationship with the emergence of cooling-rate memory.** The dotted vertical lines in Fig. 2 mark the memory-onset temperatures of the $10^{10}/10^{11}$ K $s^{-1}$ pair (Section 3.3). In the Cu-rich compositions, particularly $Cu_{64}Zr_{36}$, the FI profiles begin to separate markedly near the memory onset, whereas the coverage profiles remain similar, suggesting that cooling-history information emerges first in selected local environments rather than as a uniform shift of the common Voronoi motifs. In Zr-rich compositions, where full icosahedra are scarce and weakly rate dependent, the memory signal may instead reside in other, distorted polyhedral environments. No single structural descriptor is therefore expected to capture cooling-history effects across the entire composition range.

Overall, Fig. 2 shows that temperature, composition and cooling rate influence different aspects of the local structural organisation of Cu–Zr glasses. Coverage primarily reflects the temperature-dependent evolution of the overall population of common local environments, whereas individual motif populations exhibit distinct compositional sensitivities to cooling history: the full icosahedron emerges as a potentially important indicator of cooling-rate effects in Cu-rich compositions, whereas other polyhedral environments become increasingly relevant in Zr-rich glasses. These observations motivate the temperature-resolved classification analysis, which determines the temperature at which the combined distribution of local descriptors becomes statistically distinguishable between cooling histories.

### *3.3. Temperature-resolved emergence of cooling-rate memory*

To determine the temperature at which the local structure becomes distinguishable with respect to cooling history, snapshots of adjacent cooling rates were compared within 50-K temperature windows with a logistic-regression classifier trained on the 41 structural descriptors (Section 2.3). Restricting each comparison to a narrow temperature interval minimises the influence of temperature-dependent structural evolution, and cross-validation over 10-K sub-blocks limits leakage between neighbouring configurations of the same trajectory. Figure 3 shows the resulting balanced accuracies as a function of temperature.

Above approximately 1000 K, the classifier performs at chance level, with a mean balanced accuracy of 0.48 across 172 windows and a mutual information of approximately 0.03 bits (Fig. S2). Only three of these windows (1.7%) are significant at $\alpha = 0.01$, a proportion comparable to that expected from false positives. Within the sensitivity of the selected descriptors, the local environments produced by different cooling histories are therefore statistically indistinguishable in the high-temperature regime, consistent with a liquid-like state whose local configurations reflect the instantaneous temperature rather than the preceding cooling trajectory.

Upon further cooling the accuracy increases progressively. Between 500 and 1000 K the mean balanced accuracy rises to approximately 0.70 across 85 windows, and about half of these windows are significant: the distributions of the local descriptors progressively diverge, and the structure is no longer determined by temperature alone but increasingly reflects the thermal history. Below 500 K all 55 windows are significant, with balanced accuracies of 0.92–1.00 (mean approximately 0.99) and an average mutual information of 0.96 bits, so the resulting glasses retain a strong and readily identifiable imprint of their cooling histories. The substantial improvement in classification performance from the high-temperature liquid to the low-temperature glass therefore indicates a progressive loss of structural equivalence between trajectories prepared at different cooling rates.

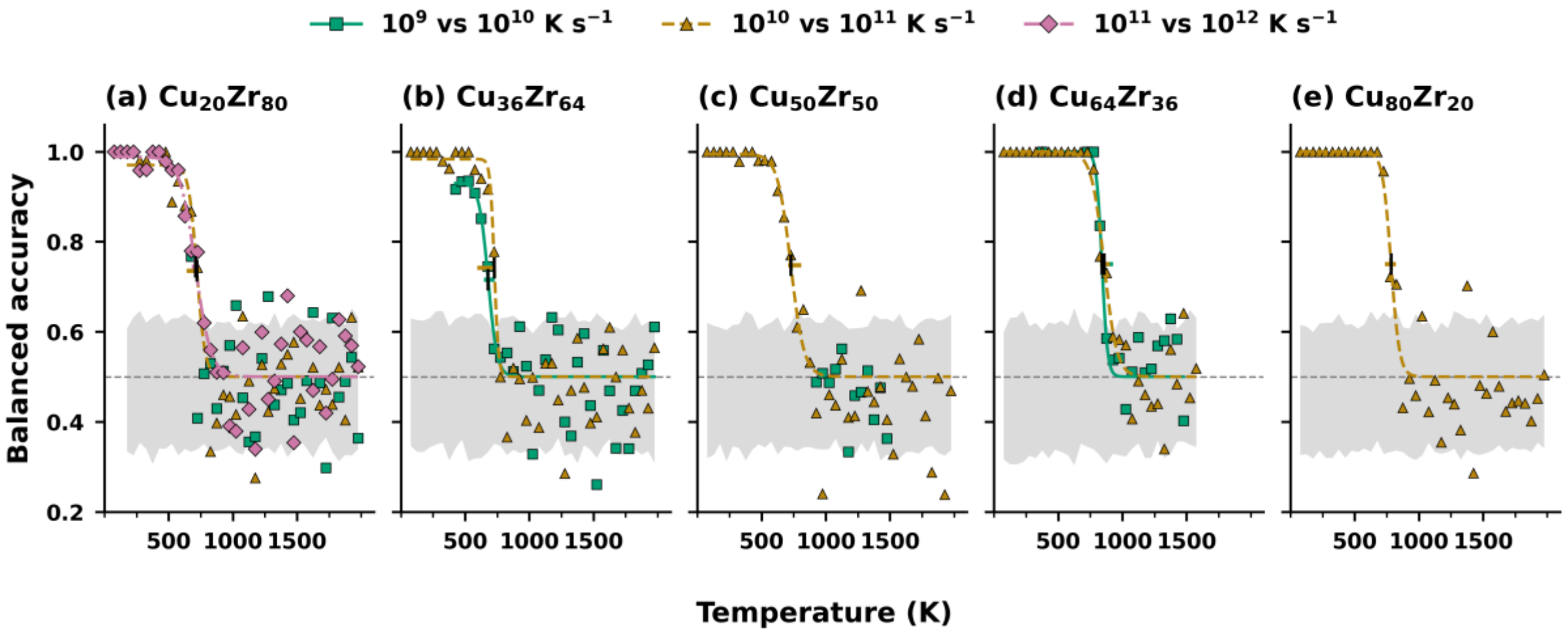

**Fig. 3.** Temperature-resolved identifiability of cooling history. Balanced accuracy of a logistic-regression classifier that assigns a single snapshot to one of two adjacent cooling rates from 41 structural features (40 motif shares and coverage), trained and tested separately in 50-K windows with cross-validation blocked in 10-K sub-blocks. Each window holds 11–37

snapshots per rate, from one run per rate; $Cu_{80}Zr_{20}$ at $10^{11}/10^{12}$ K $s^{-1}$ is omitted for too few snapshots. Colours, markers and dashes follow the faster rate of each pair, as in Fig. 2. Lines: sigmoid fits; horizontal bars: memory-onset temperature with bootstrap 95% CI (1000 resamples of windows), drawn where memory is detected above the coldest sampled window. Grey band: 5–95% range of the label-permutation null (200 permutations per window). Dashed line: chance (0.5). Above 1000 K the mean accuracy is 0.48, and 1.7% of windows are significant at $\alpha = 0.01$.

To quantify the temperature at which this distinguishability emerges, the balanced-accuracy profiles were fitted with a sigmoid describing the transition from chance level in the liquid to a high-accuracy plateau in the glass (Eq. (1)). Its midpoint defines the memory-onset temperature $T_{on}$, with uncertainty from 1000 bootstrap resamples of the temperature windows. For $10^{10}$ vs $10^{11}$ K $s^{-1}$, $T_{on}$ is 721 K (95% CI 639–735 K) for $Cu_{20}Zr_{80}$, 728 K (595–738 K) for $Cu_{36}Zr_{64}$, 728 K (704–808 K) for $Cu_{50}Zr_{50}$, 858 K (828–902 K) for $Cu_{64}Zr_{36}$ and 784 K (737–823 K) for $Cu_{80}Zr_{20}$ (Table 1). Over all detectable adjacent-rate comparisons, the onsets span approximately 680–858 K, the fitted transition widths 16–60 K and the glassy plateaus 0.93–1.00, indicating a relatively sharp transition to strong structural distinguishability.

The onset temperatures depend markedly on composition. The Zr-rich compositions give 680–728 K across the detectable rate pairs and $Cu_{50}Zr_{50}$ a comparable 728 K, whereas $Cu_{80}Zr_{20}$ gives an intermediate 784 K and $Cu_{64}Zr_{36}$ the highest values, 858 K for the $10^{10}/10^{11}$ K $s^{-1}$ pair and 842 K for the $10^{9}/10^{10}$ K $s^{-1}$ pair. Within the investigated composition and cooling-rate ranges, the earliest emergence of structural memory thus occurs near $Cu_{64}Zr_{36}$.

**Table 1.** Memory-onset temperatures (logistic regression, 50-K windows) and structural kink temperature of the faster-cooled run for each rate pair with a usable onset.

| Composition | Rates (K $s^{-1}$) | $T_{on}$ (K) [95% CI] | Permutation onset (K) | w (K) | $T_k$ of faster run (K) [95% CI] | $T_{on} - T_k$ (K) |
|---|---|---|---|---|---|---|
| $Cu_{20}Zr_{80}$ | $10^{10}/10^{11}$ | 721 [639–735] | 725 | 32 | 704 [692–718] | 17 |
| $Cu_{20}Zr_{80}$ | $10^{11}/10^{12}$ | 710 [683–736] | 725 | 60 | 710 [698–726] | 0 |
| $Cu_{36}Zr_{64}$ | $10^{9}/10^{10}$ | 680 [648–730] | 675 | 35 | 663 [645–677] | 17 |
| $Cu_{36}Zr_{64}$ | $10^{10}/10^{11}$ | 728 [595–738] | 725 | 16 | 688 [670–712] | 40 |
| $Cu_{50}Zr_{50}$ | $10^{10}/10^{11}$ | 728 [704–808] | 725 | 52 | 665 [645–697] | 63 |
| $Cu_{64}Zr_{36}$ | $10^{9}/10^{10}$ | 842 [827–928] | 825 | 22 | 666 [606–720] | 176 |
| $Cu_{64}Zr_{36}$ | $10^{10}/10^{11}$ | 858 [828–902] | 875 | 49 | 679 [639–715] | 179 |
| $Cu_{80}Zr_{20}$ | $10^{10}/10^{11}$ | 784 [737–823] | 825 | 33 | 696 [668–728] | 88 |

$T_{on}$: sigmoid midpoint with bootstrap 95% CI (1000 resamples of windows). w: width of the logistic step in Eq. (1). $T_k$: coverage kink of the faster-cooled run with moving-block bootstrap 95% CI. Not usable: $Cu_{20}Zr_{80}$ at $10^{9}/10^{10}$ K $s^{-1}$ (onset at the cold edge, 676 K), $Cu_{50}Zr_{50}$ at $10^{9}/10^{10}$ K $s^{-1}$ (the $10^{9}$ K $s^{-1}$ run never reaches the glass) and $Cu_{80}Zr_{20}$ at $10^{11}/10^{12}$ K $s^{-1}$ (no window with 10 snapshots of the $10^{12}$ K $s^{-1}$ run). Classifier and window variants, buffered cross-validation and corrected permutation onsets are listed in Table S2.

The onset temperatures are relatively insensitive to the classification approach and window width. Permutation-derived onsets agree with the sigmoid midpoints within 41 K (median difference approximately 10 K), and random forests, gradient boosting, a neural network and alternative 25-K and 100-K windows shift the onsets by approximately 14–28 K for Cu-rich and 32–62 K for Zr-rich compositions (Fig. S1; Table S2). That a linear classifier identifies the same onsets as nonlinear models suggests that the structural separation is largely carried by systematic changes in individual motif populations rather than by complex nonlinear interactions between descriptors. Buffered cross-validation and false-discovery-rate control are examined in Section 3.8.

The onset estimates are constrained by the temperature coverage and sampling of the trajectories. The $Cu_{20}Zr_{80}$ comparison at $10^9/10^{10}$ K $s^{-1}$ reaches the lower end of the sampled range before the onset transition is complete, the $Cu_{50}Zr_{50}$ trajectory at $10^9$ K $s^{-1}$ does not reach the glass, and the $Cu_{80}Zr_{20}$ comparison at $10^{11}/10^{12}$ K $s^{-1}$ does not meet the minimum sampling requirement; these comparisons were excluded from the quantitative onset estimates. Overall, cooling-rate memory emerges over a composition-dependent temperature interval: above approximately 1000 K the local descriptors carry little information about cooling history, below 500 K they allow nearly perfect classification, and the onset in between differs substantially between compositions, so the structural response to cooling depends on composition as well as on cooling rate.

### *3.4. Relationship between memory onset and structural kink temperature*

The memory-onset temperature $T_{on}$ was compared with the characteristic kink temperature $T_k$, derived independently from the temperature dependence of coverage by fitting a continuous two-segment linear model [44] over 300–1400 K (Fig. A.1). Figure 4 shows both temperatures as functions of alloy composition and cooling rate.

**Composition dependence of memory onset and structural kink temperatures.** Figure 4(a) compares the memory onsets of the $10^{10}/10^{11}$ K $s^{-1}$ pair with the coverage kinks of the individual trajectories. For $Cu_{20}Zr_{80}$, the memory onset occurs at 721 K, whereas the kinks of the $10^{10}$ and $10^{11}$ K $s^{-1}$ trajectories are approximately 677 and 704 K, so the onset lies only 17 K above the kink of the faster-cooled trajectory. For $Cu_{36}Zr_{64}$, the onset of 728 K lies approximately 40 K above the corresponding kink of 688 K. In both Zr-rich compositions the confidence intervals of the onset and faster-run kink overlap, so the two temperatures are statistically compatible within the present uncertainties.

A different behaviour emerges with increasing Cu concentration. At $Cu_{50}Zr_{50}$, the memory onset of approximately 728 K lies about 63 K above the faster-run kink of 665 K. At $Cu_{64}Zr_{36}$, the onset of 858 K lies about 179 K above the kink of approximately 679 K, the largest separation observed, and $Cu_{80}Zr_{20}$ shows an intermediate separation of 88 K (784 vs 696 K). For these Cu-rich compositions the confidence intervals of onset and kink do not overlap (Table 1).

These observations reveal two distinct compositional regimes. In Zr-rich alloys, detectable structural memory emerges approximately at the coverage-derived kink temperature. In Cu-rich alloys, particularly $Cu_{64}Zr_{36}$, the structural distributions of different cooling histories become distinguishable substantially above the temperature at which coverage changes its slope. The emergence of cooling-history dependence therefore cannot be assumed to coincide universally with a single structural marker of vitrification.

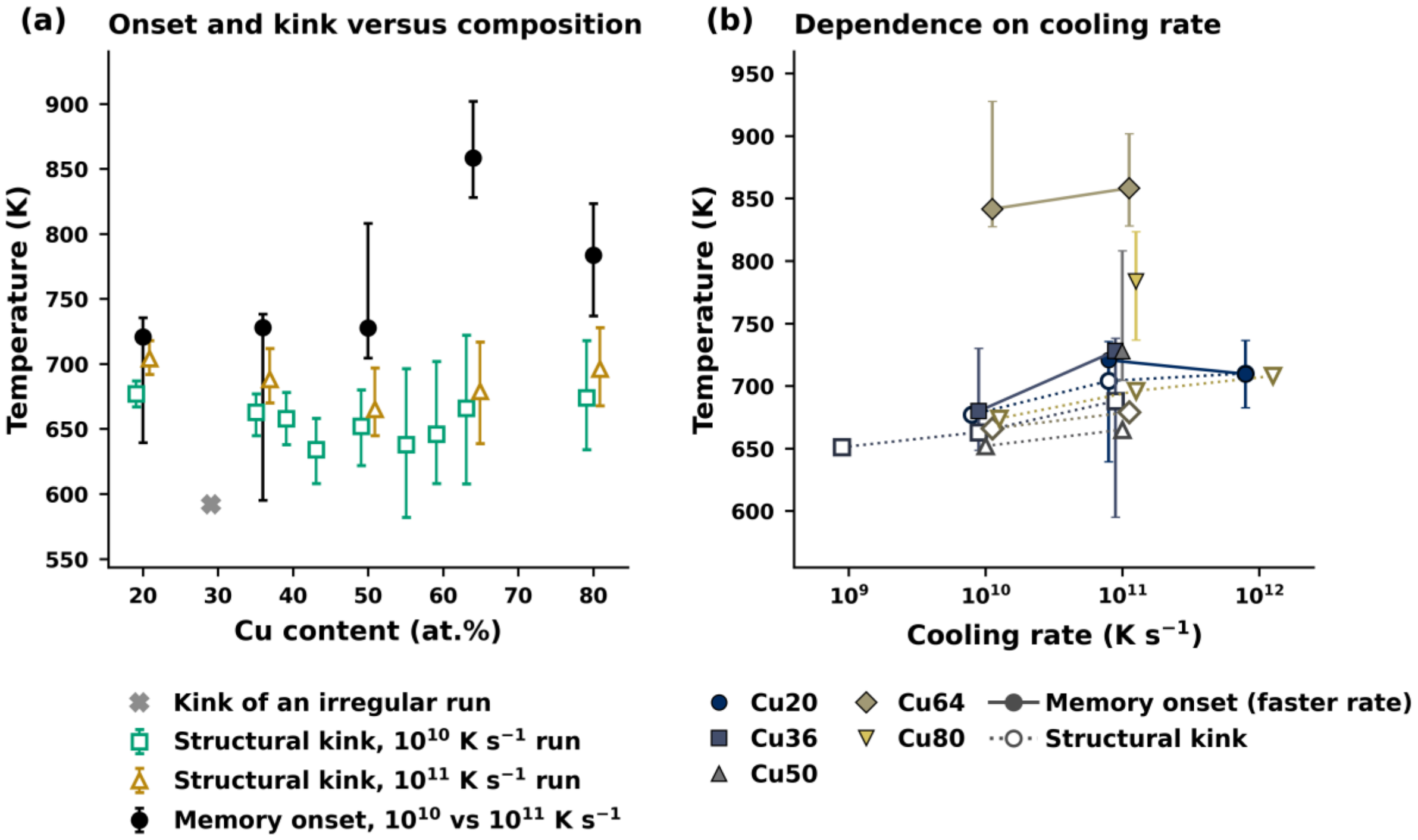

**Fig. 4.** Memory-onset temperature versus composition and cooling rate. (a) Onset for $10^{10}/10^{11}$ K $s^{-1}$ (filled circles; bootstrap 95% CI) and structural kink temperatures of the $10^{10}$ K $s^{-1}$ (open squares) and $10^{11}$ K $s^{-1}$ runs (open triangles), from continuous two-line fits of coverage versus temperature over 300–1400 K (Fig. A.1) with moving-block bootstrap 95% CI; symbols are offset horizontally for clarity. Grey cross: kink of the irregular $Cu_{30}Zr_{70}$ run (Note S5). (b) Onsets plotted at the faster rate of each pair (filled symbols, solid lines) and kink temperatures at each run's own rate (open symbols, dotted lines). If memory appeared only when the faster-cooled run fell out of equilibrium, each onset would coincide with the kink of its faster member.

**Dependence of memory onset and structural kink on cooling rate.** Figure 4(b) plots the memory onsets at the faster cooling rate of each pair and the kinks at the cooling rates of the individual trajectories. If cooling-rate memory emerged only when the faster-cooled trajectory fell out of structural equilibrium, each onset would coincide with the kink of its faster-cooled member. The kinks generally increase with cooling rate, consistent with the expected rate dependence of vitrification [17,19]: faster cooling leaves less time for structural relaxation, so the system departs from the equilibrium liquid at a higher temperature. Across the regular trajectories, the kinks increase by approximately 13–19 K per decade of cooling rate, and the nine regular trajectories at $10^{10}$ K $s^{-1}$ give kinks within the narrow interval of approximately 634–677 K, with overlapping confidence intervals (Table S1). The coverage kink is therefore less sensitive to composition than the memory onset.

The memory onsets, in contrast, vary little between the available rate pairs at a given composition: approximately 842 and 858 K for the $10^{9}/10^{10}$ and $10^{10}/10^{11}$ K $s^{-1}$ comparisons at $Cu_{64}Zr_{36}$, 710 and 721 K for the $10^{11}/10^{12}$ and $10^{10}/10^{11}$ K $s^{-1}$ comparisons at $Cu_{20}Zr_{80}$, and 680 and 728 K at $Cu_{36}Zr_{64}$, in each case with overlapping confidence intervals. The contrast is most evident at $Cu_{64}Zr_{36}$, where the coverage kink remains close to approximately 670 K across the cooling rates, whereas cooling-history dependence emerges at approximately 840–860 K, well before coverage changes its temperature dependence. The large difference between $T_{on}$ and $T_{k}$, together with the weak dependence of $T_{on}$ on the rate pair, suggests that alloy composition plays an important role in setting the temperature at which local structural memory becomes detectable.

**Possible physical origins of the onset–kink separation.** The separation, particularly in Cu-rich compositions, admits two physically plausible interpretations. The first is a composition-dependent, multistage development of structural arrest, in which different local environments lose their ability to follow the changing temperature at different stages of cooling. In Zr-rich alloys, where full icosahedra are few, cooling-history dependence may arise from a broader redistribution of distorted environments near the coverage kink, so onset and kink remain close. In Cu-rich alloys, the large population of icosahedral environments introduces an additional structural degree of freedom that may become sensitive to cooling history at a higher temperature: once these locally favoured environments relax too slowly to maintain their equilibrium distribution, their populations retain information about the cooling trajectory even while the overall coverage remains similar between histories. The pronounced separation at $Cu_{64}Zr_{36}$ is consistent with this interpretation, because the FI populations of the $10^{10}$ and $10^{11}$ K $s^{-1}$ trajectories begin to diverge near the memory onset (Fig. 2a), whereas their coverage profiles remain close.

Independent MD studies are consistent with this picture, although they used different system sizes and protocols. In $Cu_{64}Zr_{36}$, the connectivity of the icosahedral network changes fastest between 1100 and 800 K and its static length scale grows sharply on approaching the glass transition, whereas $Cu_{50}Zr_{50}$ shows no comparable unification of the network [49]. In simulations relaxed for 20 ns at each temperature, icosahedral domains merge into one system-spanning network by 825 K, above that model's calorimetric glass transition of about 750 K [50], and locally favoured structures are widely implicated in dynamical arrest [51].

The second interpretation is that the coverage-derived kink is a relatively late structural marker of vitrification in Cu-rich compositions rather than the temperature at which the system first becomes dynamically arrested. As an aggregate descriptor of common Voronoi environments, coverage may respond weakly to the earliest changes in specific locally favoured configurations, so the actual structural or dynamical transition could lie closer to the memory onset. Previous MD studies of Cu-rich Cu–Zr alloys placed glass-transition-related changes above the kink temperatures found here: near 850 K for $Cu_{64.5}Zr_{35.5}$, from inflections of the potential energy and the splitting of the second peak of the pair distribution function [21], and at about 750 K from a calorimetric criterion [50], although different interatomic potentials, system sizes, cooling protocols and criteria prevent a direct quantitative comparison. The present dataset holds only motif counts, temperatures, compositions and cooling rates and so cannot distinguish conclusively between the two interpretations; temperature-dependent potential energy and volume, together with structural relaxation times or intermediate scattering functions, would show whether the separation reflects sequential freezing of different local environments or a delayed response of coverage to the underlying glass transition.

Overall, the temperature at which cooling-history information becomes detectable is not equivalent to the coverage kink: the two nearly coincide in Zr-rich compositions but differ by approximately 179 K at $Cu_{64}Zr_{36}$. The classifier-derived onset measures when the selected local features become distinguishable between cooling histories, whereas the kink characterises a change in the temperature dependence of the overall population of common environments. Sections 3.7 and 3.8 show that this separation persists without a classifier and under alternative validation choices.

### ***3.5. Structural features encoding cooling-rate memory and temperature***

To identify the local environments that encode cooling history, the descriptors were compared individually between glasses produced at $10^{10}$ and $10^{11}$ K $s^{-1}$, using snapshots below 500 K (Section 2.5); positive SMD values indicate a larger population after faster cooling and negative values a smaller one. Figure 5(a) shows the 18 features with the largest average absolute differences, together with the full icosahedron, the $\langle 1,0,9,3,0 \rangle$ motif and coverage.

The structural differences depend strongly on composition. The number of features with $|SMD| \geq 1$ increases from 5 at $Cu_{20}Zr_{80}$ to 8 at $Cu_{36}Zr_{64}$, 11 at $Cu_{50}Zr_{50}$, 32 at $Cu_{64}Zr_{36}$ and 26 at $Cu_{80}Zr_{20}$, so the two cooling histories become distinguishable through more local environments as the Cu content increases. At $Cu_{64}Zr_{36}$, 32 of the 41 descriptors differ by at least one pooled standard deviation and 14 by more than two; at $Cu_{80}Zr_{20}$, 26 exceed one and four exceed two standard deviations.

The full icosahedron shows the most pronounced cooling-rate difference in the Cu-rich compositions, with SMD values of −7.8 at $Cu_{64}Zr_{36}$ and −5.1 at $Cu_{80}Zr_{20}$ (block-bootstrap intervals in Section 3.8), larger than those of any other descriptor there and consistent with the larger FI populations after slower cooling in Fig. 2(a). In the Zr-rich glasses its difference is negligible or weak, with SMD values of approximately 0.1 at $Cu_{20}Zr_{80}$ and 0.8 at $Cu_{36}Zr_{64}$; there the largest differences are distributed among distorted polyhedra. At $Cu_{20}Zr_{80}$, ⟨0,4,4,6,0⟩ shows an SMD of approximately +2.0 and ⟨0,1,10,4,0⟩ approximately −1.9, and at $Cu_{36}Zr_{64}$ ⟨0,1,10,5,0⟩ and ⟨0,1,10,2,0⟩ show approximately −1.7 and −1.6. Structural memory in Zr-rich glasses is thus associated with several distorted local environments rather than with full icosahedral ordering, and the dominant memory-bearing features change with composition.

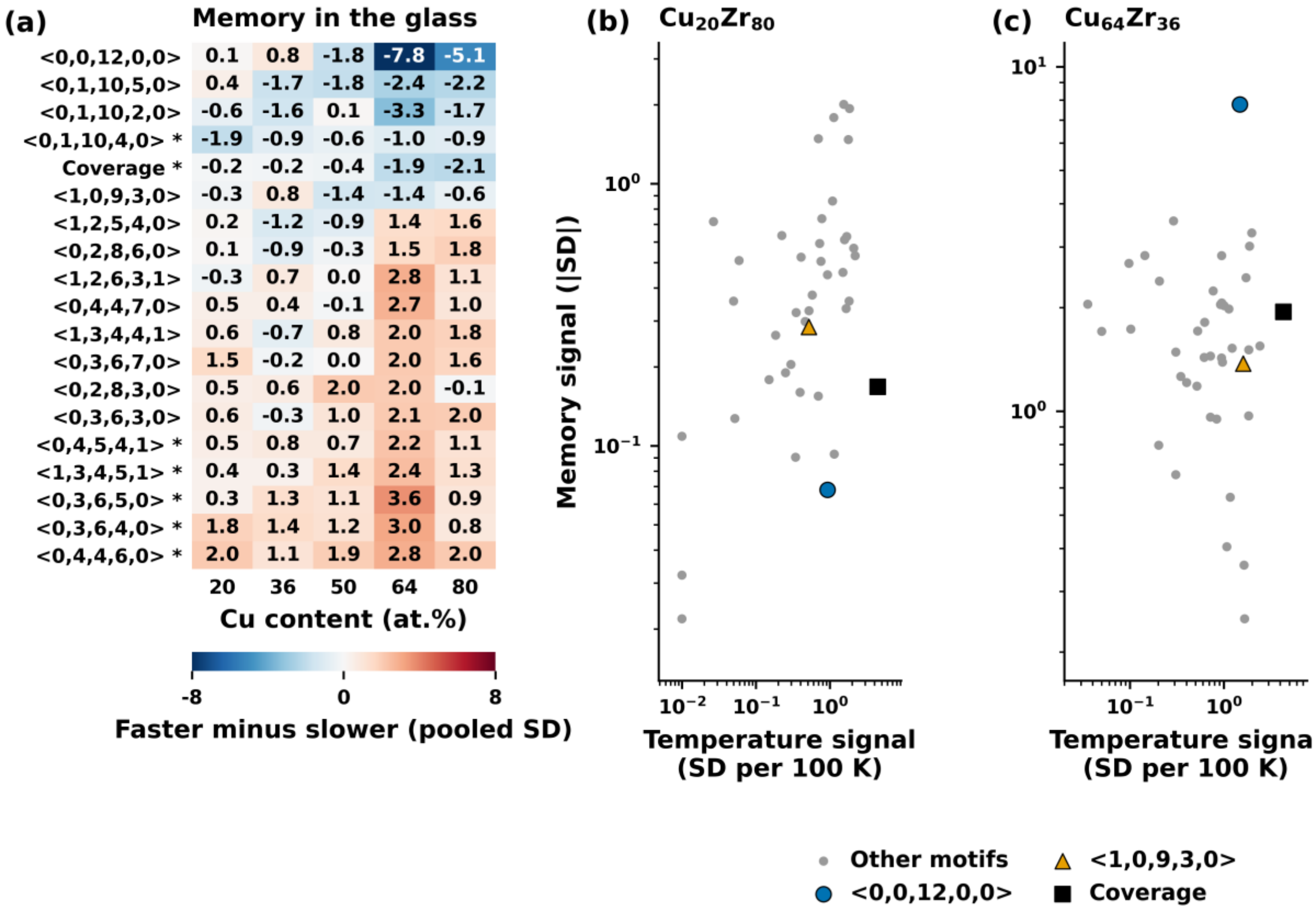

**Fig. 5.** Which features carry cooling-rate memory, and which carry temperature. (a) Standardised mean difference between the $10^{11}$ and $10^{10}$ K $s^{-1}$ glasses ($T < 500$ K) for each feature: difference of means divided by the pooled standard deviation (positive: more common after faster cooling). Rows: the 18 features with the largest mean absolute difference, plus the full icosahedron, ⟨1,0,9,3,0⟩ and coverage, ordered by the mean across compositions; * marks

features whose sign is the same at every composition. Colours saturate at ±8; printed values are not clipped. n = 176–227 glassy snapshots per run, one run per rate; block-bootstrap intervals for the largest values are shown in Fig. A.2. (b, c) Memory signal (|SMD| in the glass) against temperature signal (slope per 100 K, in units of the residual standard deviation, in the equilibrium liquid of the $10^{10}$ K $s^{-1}$ run from 100 K above the memory onset to 1500 K) for every feature at $Cu_{20}Zr_{80}$ and $Cu_{64}Zr_{36}$; values below 0.01 are drawn at 0.01.

Despite this compositional variation, a subset of descriptors responds consistently to faster cooling. Thirteen of the 41 features change in the same direction at all five compositions, considerably more than the 2.6 expected from random, independent sign assignments (Table S3; Note S6). Coverage and the ⟨0,1,10,4,0⟩ motif decrease after faster cooling, whereas several higher-coordination distorted polyhedra, including ⟨0,4,4,6,0⟩, ⟨0,3,6,4,0⟩ and ⟨0,3,6,5,0⟩, increase at all five compositions. Faster cooling therefore produces a shared redistribution of local environments, even though the magnitude of the response and the dominant memory-bearing motifs vary with composition. The ⟨1,0,9,3,0⟩ motif, in contrast, decreases after faster cooling at four of the five compositions, most strongly at $Cu_{50}Zr_{50}$ and $Cu_{64}Zr_{36}$ (SMD approximately −1.4), but increases at $Cu_{36}Zr_{64}$ (approximately +0.8), so it is not a universal signature of faster cooling.

**Memory signal versus temperature signal.** The memory signal of each feature can be compared with its temperature signal, the slope of the feature against temperature in the equilibrium liquid in units of its residual standard deviation per 100 K (Section 2.5; Fig. 5b,c). Coverage has the strongest temperature sensitivity, approximately 4.0–4.4 residual standard deviations per 100 K, but a weak memory signal up to 50 at.% Cu (|SMD| approximately 0.2–0.4); even at $Cu_{64}Zr_{36}$ and $Cu_{80}Zr_{20}$, where its memory signal rises to approximately 1.9–2.1, it remains far weaker than that of the full icosahedron. The FI population, conversely, has a moderate temperature signal of approximately 0.9–1.5 residual standard deviations per 100 K but is an exceptionally strong memory carrier in Cu-rich glasses (|SMD| 7.8 at $Cu_{64}Zr_{36}$ and 5.1 at $Cu_{80}Zr_{20}$), while remaining nearly negligible at $Cu_{20}Zr_{80}$, which highlights the composition-dependent role of icosahedral ordering in retaining information about thermal history. At $Cu_{64}Zr_{36}$ the FI populations of the two cooling histories separate strongly despite similar coverage profiles, so specific local environments can redistribute substantially without a large change in their aggregate coverage.

Across all 41 descriptors, the Spearman correlation between memory and temperature signals is weak from $Cu_{36}Zr_{64}$ to $Cu_{80}Zr_{20}$ ($\rho = -0.18$ to $0.23$, $p \geq 0.14$) and moderately positive only at $Cu_{20}Zr_{80}$ ($\rho = 0.47$, $p = 0.002$). Because motif shares are linked through coverage, these p-values treat correlated features as independent and serve as a guide only. Except at $Cu_{20}Zr_{80}$, the features most sensitive to temperature are thus not systematically those that differ most between cooling histories: coverage primarily tracks the temperature-dependent abundance of common local structures, whereas the populations of particular motifs carry more selective information about the cooling trajectory, with distorted polyhedra contributing more strongly in Zr-rich glasses and full icosahedra dominating in Cu-rich glasses. This composition-dependent redistribution of structural information offers a structural rationale for the different memory onsets in Fig. 3 and for the onset–kink separation in Fig. 4.

### *3.6. Testing the systematic ordering of cooling-rate-dependent structural changes*

A central limitation of the preceding comparisons is that each composition–cooling-rate condition is represented by a single MD trajectory, so differences between two trajectories may reflect both systematic effects of cooling rate and trajectory-specific structural fluctuations. To examine whether the observed differences follow an ordered dependence on cooling rate, a rate-ladder analysis was performed for the four compositions represented by three cooling rates: $Cu_{20}Zr_{80}$, $Cu_{36}Zr_{64}$, $Cu_{64}Zr_{36}$ and $Cu_{80}Zr_{20}$ (Fig. 6).

For each composition, two trajectories define a structural reference axis, with the slower and faster runs at 0 and 1, and the mean structure of the third trajectory is projected onto this axis (Section 2.6; Eq. (2)). If each decade of cooling rate changes the structure by the same step, a trajectory cooled one decade faster than the faster reference run lies near 2, and one cooled a decade slower than the slower reference run near $-1$; if trajectory-specific fluctuations dominated, the projected position would stay close to the scatter-only reference of 0.5. The analysis therefore tests the consistency of structural changes across the cooling-rate ladder rather than whether two individual trajectories can be distinguished. Above 1000 K, all four compositions give median positions close to this reference (approximately 0.44–0.59), so the differences between trajectories are not ordered by cooling rate in the liquid, consistent with the chance-level classification of Fig. 3.

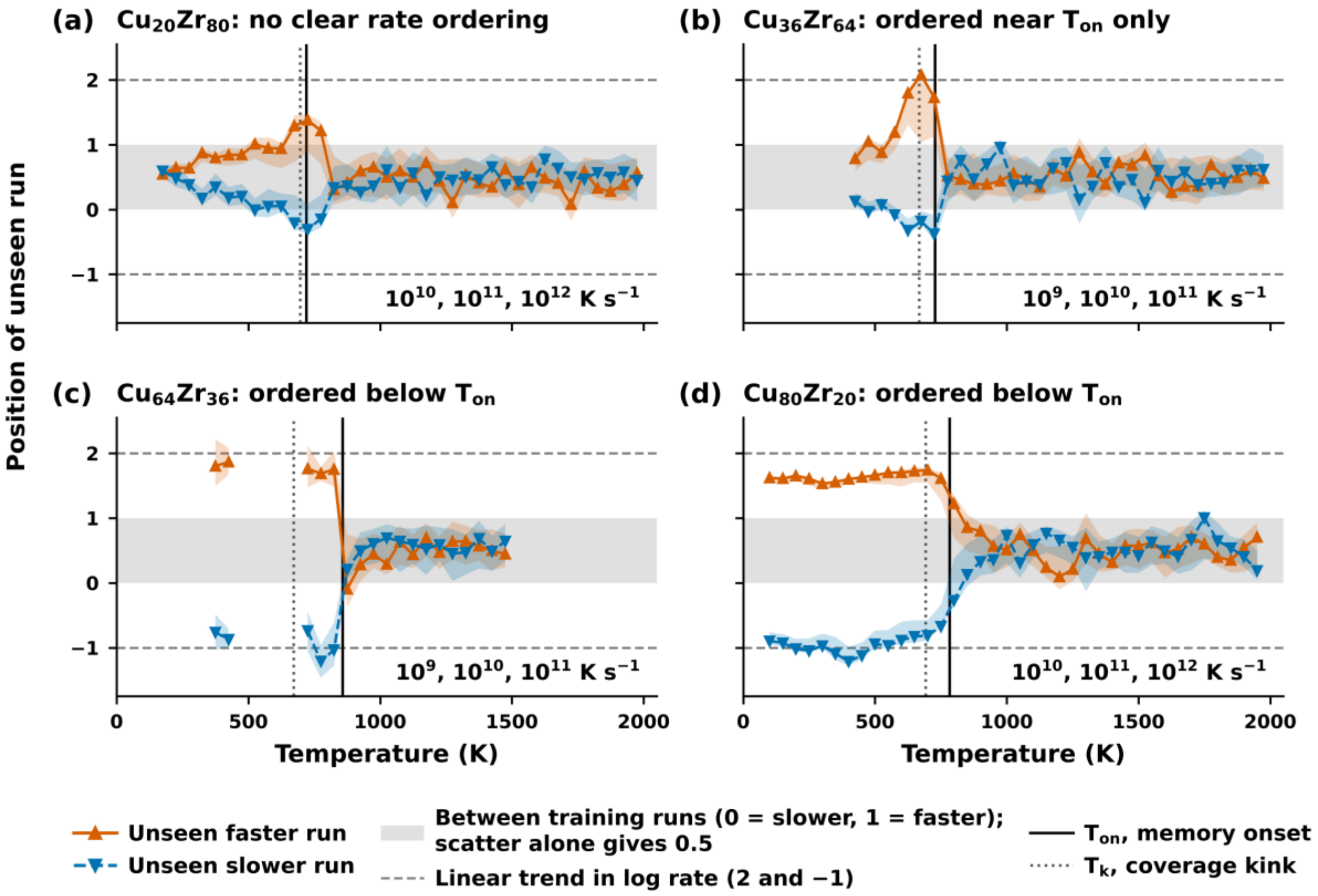

**Fig. 6.** Rate ordering of the structural differences across three MD runs. For each composition simulated at three cooling rates, two runs define an axis on which the slower lies at 0 and the faster at 1, and the mean structure of the third run is projected onto it (Eq. (2)); upward triangles: unseen faster run; downward triangles: unseen slower run. A structural change of equal size per decade of cooling rate places them at 2 and −1 (dashed lines), whereas run-to-run scatter alone places them near 0.5, between the training runs (grey band). Coloured bands: 95% bootstrap intervals from resampling 10-K blocks within each run; they reflect snapshot sampling only. Solid and dotted vertical lines mark the memory onset of the $10^{10}/10^{11}$ K $s^{-1}$ pair and the mean coverage kink of the three runs. Windows are 50 K wide ($Cu_{80}Zr_{20}$: 100 K, stepped by 50 K, with the denser runs thinned to the temperatures of the $10^{12}$ K $s^{-1}$ run) and hold 4–31 snapshots per run. Glass-range values are listed in Table S4.

A pronounced rate-dependent ordering is observed in $Cu_{64}Zr_{36}$ and $Cu_{80}Zr_{20}$. For $Cu_{64}Zr_{36}$, the unseen faster trajectory reaches a mean projected position of 1.90 over the glassy range, with a 95% interval of 1.70–2.10, whereas the unseen slower trajectory lies at −0.68 (−0.85 to −0.52). Similarly, $Cu_{80}Zr_{20}$ exhibits positions of 1.67 (1.65–1.69) and −1.16 (−1.20 to −1.12) for the faster and slower trajectories, respectively. These values approach the expected positions of 2 and −1 for a systematic response across successive decades of cooling rate. The corresponding step-alignment cosines are 0.78 and 0.88 (Eq. (3)), giving rate-alignment indices of 0.86 and 0.92 (Table S4), and the cosines remain 0.89–0.97 when the descriptors are scaled by their liquid fluctuations or left unscaled. The structural differences between neighbouring cooling rates in these two Cu-rich compositions are therefore aligned with the imposed rate ordering rather than explained by random trajectory-specific scatter alone. The ordering also appears at about the memory onset: in $Cu_{64}Zr_{36}$ the step-alignment cosine is first resolved above zero in the 800–850 K window, close to the onsets of 842–858 K, and in $Cu_{80}Zr_{20}$ in the 700–800 K window, consistent with its onset of 784 K; in both, it persists into the glass.

In contrast, $Cu_{20}Zr_{80}$ shows no clear and persistent ordering. Its unseen faster and slower trajectories lie at 0.76 (0.71–0.81) and 0.32 (0.26–0.41) over the glassy range, within the band between the two training runs and much closer to the scatter-only reference than in $Cu_{64}Zr_{36}$ and $Cu_{80}Zr_{20}$. The negative step-alignment cosine (−0.28) and the absence of any temperature window with a cosine resolved above zero indicate that its differences do not follow the rate ordering; they are weak and may contain a substantial contribution from trajectory-specific fluctuations or non-monotonic structural responses. $Cu_{36}Zr_{64}$ shows an intermediate behaviour: near the memory onset the unseen faster trajectory reaches projected positions of approximately 1.7–2.1, a clear rate-ordered separation, but the ordering weakens on further cooling, with glass-range positions of 1.07 (0.91–1.11) and −0.04 (−0.08 to 0.05) and a step-alignment cosine of only 0.05.

The rate-ladder analysis therefore distinguishes the emergence of structural distinguishability from the persistence of a systematic cooling-rate ordering: the strongest and most persistent ordering occurs in $Cu_{64}Zr_{36}$ and $Cu_{80}Zr_{20}$, whereas $Cu_{20}Zr_{80}$ shows weak ordering and $Cu_{36}Zr_{64}$ a transient response near the onset. These findings support a composition-dependent interpretation of cooling-rate memory and emphasise the importance of distinguishing pairwise structural distinguishability from a reproducible monotonic response to cooling rate. The analysis is based on three individual trajectories per composition rather than independent replicate simulations, so the projected positions and their intervals quantify snapshot-level sampling uncertainty, not between-run variability. In addition, the rate-alignment index equals the systematic share of the squared difference between neighbouring rates only if the trajectory scatter is equal and independent in every run and each decade of cooling rate changes the structure by the same step; it is therefore used as an index rather than as a variance decomposition. The results provide evidence for rate-ordered structural changes in the available Cu-rich trajectories, but independent replicas remain necessary to establish their reproducibility across separate MD initialisations.

### ***3.7. Direct structural divergence and the origin of the onset–kink separation***

To examine the onset–kink separation independently of the classifier, the temperature at which individual descriptors begin to diverge between the $10^{10}$ and $10^{11}$ K $s^{-1}$ trajectories was evaluated directly (Section 2.7): for the FI population and coverage in $Cu_{64}Zr_{36}$ and $Cu_{80}Zr_{20}$, and for the individual Voronoi motifs at all five compositions (Fig. 7). Figure 7(a,b) expresses the differences relative to their noise level, so that the separation between cooling histories is judged against the fluctuations within the trajectories; the shaded region marks differences within three noise levels. In the hot liquid both descriptors remain within this band. On cooling, each leaves the band at a characteristic temperature and then grows steadily, reaching about 150 ($Cu_{64}Zr_{36}$) and 90 ($Cu_{80}Zr_{20}$) noise levels for the FI population and about 16 for coverage in the glass, so the onset of distinguishability depends on the local environment examined.

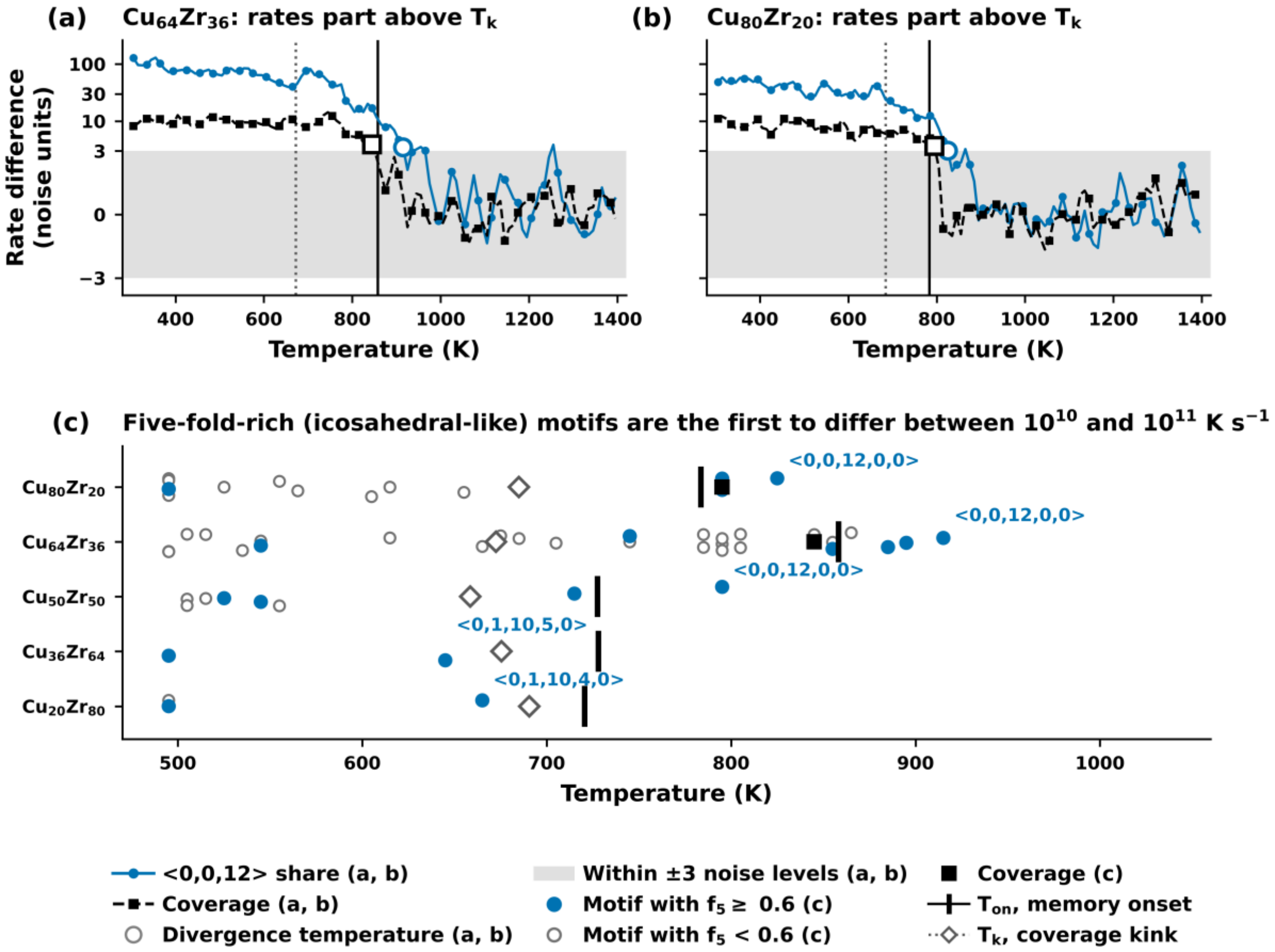

**Fig. 7.** Classifier-free divergence of structural descriptors between the $10^{10}$ and $10^{11}$ K $s^{-1}$ runs. (a, b) Difference of the full-icosahedron share ⟨0,0,12,0,0⟩ and of coverage between the two runs at $Cu_{64}Zr_{36}$ and $Cu_{80}Zr_{20}$, in units of its noise level, with the sign chosen so that the glass difference is positive; the axis is linear within ±3 noise levels and logarithmic beyond. Grey band: within ±3 noise levels; open markers: divergence temperatures; solid and dotted vertical

lines: memory onset and coverage kink. (c) Divergence temperatures of all memory carriers ($|\mathrm{SMD}| \geq 1$ in the glass) at the five multi-rate compositions: filled circles, motifs with a five-fold face fraction $f_5 \geq 0.6$; open circles, $f_5 < 0.6$; black squares, coverage; vertical bars, memory onset; diamonds, mean coverage kink of the two runs. Labels name the earliest-diverging motif; points at 495 K are features whose divergence is resolved only below 500 K. Values are listed in Table S5.

For $Cu_{64}Zr_{36}$, the FI difference leaves the noise band at 915 K (95% interval 895–965 K), about 57 K above the classifier-derived memory onset, and grows rapidly below this temperature. Coverage diverges later, at approximately 845 K (95% interval 815–865 K), which is still substantially higher than its own kink temperature of approximately 679 K. The difference between the direct coverage-divergence temperature and the kink is therefore approximately 166 K, close to the 179 K between the memory-onset and kink estimates in Fig. 4, so the large onset–kink gap is also present in the direct structural comparison and is not solely an outcome of the logistic-regression classification. A similar separation is observed in $Cu_{80}Zr_{20}$, where the FI difference leaves the noise band at 825 K (805–875 K) and coverage at approximately 795 K (785–805 K), about 99 K above its kink of approximately 696 K and consistent with the 88 K separation from the classifier-derived onset. In both Cu-rich compositions the structural distributions thus become distinguishable well above the coverage kink, and the onset–kink separation reflects a real feature of the available trajectories rather than an artefact of the machine-learning classifier.

The comparison of individual motif divergence temperatures provides further insight into the local structural environments responsible for this behaviour (Fig. 7c). Across the five compositions, the motifs that exhibit the earliest detectable separation between cooling histories are enriched in five-fold Voronoi faces. In $Cu_{50}Zr_{50}$ and the Cu-rich compositions, the full icosahedron, $\langle 0,0,12,0,0 \rangle$, is the earliest separating motif, with divergence temperatures of approximately 915 K in $Cu_{64}Zr_{36}$, 825 K in $Cu_{80}Zr_{20}$ and 795 K in $Cu_{50}Zr_{50}$. In the Zr-rich compositions, different five-fold-rich environments separate first: $\langle 0,1,10,5,0 \rangle$ at approximately 645 K in $Cu_{36}Zr_{64}$ and $\langle 0,1,10,4,0 \rangle$ at approximately 665 K in $Cu_{20}Zr_{80}$. The same motifs lead when the noise level is taken as constant from the hot liquid instead of being scaled with temperature (Note S9). Structural memory is therefore not associated with a single universal Voronoi motif but with a family of local environments of substantial five-fold character, consistent with the feature-level analysis of Fig. 5. The divergence of a motif should not be read as direct evidence of its dynamical arrest or causal role in vitrification; it shows that its population becomes distinguishable between the available trajectories at that temperature.

The direct divergence analysis therefore supports two conclusions. First, the separation between memory onset and the coverage-derived kink in Cu-rich compositions is present in the underlying structural signals and does not depend on a machine-learning classifier. Second, the local environments that first distinguish cooling histories are enriched in five-fold faces, with full icosahedra dominating the earliest response in Cu-rich alloys and distorted five-fold-rich motifs contributing in Zr-rich compositions. These observations provide further support for a composition-dependent structural encoding of cooling history and reinforce the distinction between the emergence of local structural memory and the later change in the temperature dependence of aggregate coverage.

### ***3.8. Robustness of the statistical analysis***

The robustness of the analysis was examined with respect to temporal correlations, cross-validation strategy, uncertainty estimation and multiple-hypothesis testing (Section 2.8; Figs. A.2 and A.3; Note S10; Table S2). The lag-1 autocorrelation of consecutive saved snapshots, averaged over the 41 descriptors, remained between −0.13 and 0.12 across the sampled temperature range in every run except the irregular $Cu_{30}Zr_{70}$ run (Fig. A.2a), indicating weak correlation between neighbouring saved configurations; in these runs the implied effective sample size is at least 78% of the number of snapshots in every window. Resampling the glassy snapshots in whole 50-K temperature blocks gave a full-icosahedron SMD of −7.8 with a 95% interval of −13.1 to −6.4 for $Cu_{64}Zr_{36}$, compared with −8.2 to −7.4 under snapshot-level resampling (Fig. A.2b), and an interval of −8.8 to −4.1 around −5.1 for $Cu_{80}Zr_{20}$ (Fig. A.2c). Of the memory carriers, 26 of 32 at $Cu_{64}Zr_{36}$ and 18 of 26 at $Cu_{80}Zr_{20}$ keep their whole block-bootstrap interval beyond $|SMD| = 1$, so the pronounced FI population differences in Cu-rich glasses are not a consequence of treating individual snapshots as independent observations.

To assess potential information leakage between neighbouring temperature blocks, the classification analysis was repeated using buffered cross-validation, in which the two neighbouring blocks were also excluded from the training set when a test block was evaluated (Fig. A.3a). The resulting memory-onset temperatures were lower than the original blocked cross-validation estimates by a median of 27 K, with changes ranging from −76 to +46 K (Fig. A.3c; Table S2). About a third of the accompanying loss in accuracy between 500 and 1000 K (from 0.703 to 0.678) arises simply from training on fewer blocks, as shown by a same-size control that kept the nearest blocks (0.694). For $Cu_{64}Zr_{36}$, the onset for the $10^{10}/10^{11}$ K $s^{-1}$ pair shifted from 858 to 817 K, so the onset remained substantially above the coverage-derived kink, with the separation ranging from approximately 138 to 179 K across the validation schemes, and 166 K in the classifier-free comparison of Section 3.7. The smaller separations shrink under buffered cross-validation, to 36 K at $Cu_{50}Zr_{50}$ and 61 K at $Cu_{80}Zr_{20}$; the onset–kink gap is therefore clearly resolved for $Cu_{64}Zr_{36}$ under every scheme, but only marginally for $Cu_{50}Zr_{50}$ and $Cu_{80}Zr_{20}$. In the Zr-rich alloys the buffered onsets lie between 60 K below ($Cu_{20}Zr_{80}$, $10^{10}/10^{11}$ K $s^{-1}$) and 63 K above ($Cu_{36}Zr_{64}$, $10^{9}/10^{10}$ K $s^{-1}$) the kink of the faster-cooled run, so there the onset stays close to the kink under both schemes.

The statistical significance of the classification results was additionally evaluated using 2000 label permutations per window, followed by Benjamini–Hochberg false-discovery-rate correction at $q = 0.01$ [47]; with the original 200 permutations, the smallest attainable p-value (0.005) is too coarse for this correction. Of the 172 windows above 1000 K, two were significant at the uncorrected $p \leq 0.01$ threshold and none remained significant after correction. In the intermediate range of 500–1000 K, 39 of the 43 windows significant at the uncorrected threshold also passed the false-discovery-rate criterion, and all 55 windows at or below 500 K remained significant after correction (Note S10; Fig. A.3b). The permutation onsets obtained with 2000 permutations were identical to the original ones for all nine pairs; after correction, six were unchanged and three moved down by 50–100 K. Across all validation and testing choices, no onset estimate lies more than 76 K from the blocked-CV sigmoid onset of Table 1 (Fig. A.3c). The progressive emergence of cooling-history information during cooling is therefore robust to the cross-validation design, to snapshot-level uncertainty estimation and to multiple-testing correction. These procedures quantify uncertainty within the available trajectories and do not establish between-run reproducibility, which would require independent MD replicas.

## 4. Implications and limitations

### *4.1. Relation to earlier work on this dataset*

Earlier studies used these simulations to uncover vacancy-like motifs [29], to regress temperature from motif populations and interpret the regressor with feature attributions [31], and to identify cooling histories of $Cu_{64}Zr_{36}$ glasses at 50 K with graph neural networks [30,32]. The present work asks a different question, namely at what temperature on cooling the structure first records the cooling rate, and answers it with a windowed two-sample test, a rate-ladder test of systematic ordering and a classifier-free divergence analysis, which to our knowledge have not been applied to these runs. The results refine two claims made with this dataset. First, the four cooling rates do not give structurally distinguishable states at every temperature [31]: they do so only below 680–860 K, and above 1000 K snapshots from different rates are statistically exchangeable. Second, the reported temperature error of 19.9 K [31] was obtained with folds, which is equivalent to a random split; Section 4.2 shows how much such errors grow when whole runs or compositions are held out. The graph-network studies identified cooling histories at 50 K [30,32], deep in the glass, where we also find near-perfect identification (balanced accuracy 0.92–1.00 below 500 K). Their accuracy rose from 81% for 686-atom cells to 99.8% for 5488-atom cells; with 21,296 atoms per snapshot, motif shares average over enough atoms that a linear model on 41 numbers suffices in the glass. What the windowed test adds is the temperature at which identification first becomes possible, the motifs that make it possible and a test of whether the differences are ordered by cooling rate.

## *4.2. Consequences for structure-based models*

How a dataset is split changes the apparent accuracy of structure-based temperature regression by up to a factor of four (Table 2; Note S2). With the 42-feature descriptor of ref. [31], the neural network reaches a mean absolute error (MAE) of 25 K under random snapshot splits, 40–41 K when whole runs are held out; and 101 K for an unseen composition. Gradient boosting behaves similarly (29 K, 46–50 K and 117 K). Ridge regression is barely affected by run-level leakage (58–60 K) but still degrades for unseen compositions (95 K). The unseen-composition errors are dominated by the end members: for the neural network they are 277 K at $Cu_{20}Zr_{80}$, 106 K at $Cu_{80}Zr_{20}$ and 123 K at $Cu_{30}Zr_{70}$, whose run is irregular, against 24–63 K for the seven interior compositions; gradient boosting misses $Cu_{80}Zr_{20}$ by 309 K. Neighbouring snapshots of one run are 2 K apart and share the run's history, so a flexible model can interpolate between them instead of generalising.

**Table 2.** Temperature regression from the 42-feature descriptor of ref. [31] under four validation protocols: MAE (K) / RMSE (K) / $R^2$.

| Validation protocol | Ridge regression | Gradient boosting | Neural network |
| --- | --- | --- | --- |
| Random 5-fold (snapshots) | 57.8 / 75.2 / 0.980 | 29.0 / 37.8 / 0.995 | 25.4 / 33.5 / 0.996 |
| 5-fold grouped by run | 60.0 / 79.1 / 0.978 | 49.9 / 77.9 / 0.979 | 40.6 / 61.0 / 0.987 |
| Leave-one-run-out | 60.1 / 79.1 / 0.978 | 46.0 / 68.7 / 0.983 | 40.0 / 58.6 / 0.988 |
| Leave-one-composition-out | 95.3 / 130.1 / 0.941 | 117.1 / 193.8 / 0.868 | 101.1 / 156.7 / 0.914 |

Neural network: hidden layers of 32, 64 and 16 units. Random five-fold splits of snapshots are equivalent to grouping folds.

Detectable memory is also not the same as transferable memory. When $\log_{10} q$ was regressed from single glassy snapshots, no model estimated the cooling rate of an unseen composition better than a constant guess, whose MAE is 0.63 decades (Fig. S3; Note S7). Gradient boosting reached 0.66 decades, ridge regression 1.33 and the neural network 4.3. For unseen runs of known compositions, only ridge regression beat the constant guess: 0.48 vs 0.66 decades, with 10 of 14 runs within half a decade against 5 of 14. Gradient boosting (0.90 decades) and the neural network (0.86) did not. The constant guess is hard to beat because 2196 of the 2501 glassy snapshots come from $10^{10}$ and $10^{11}$ K $s^{-1}$ runs. With one run per cooling rate, the composition-specific memory of Section 3.5 cannot be calibrated into an absolute meter.

Below the memory onset, temperature alone no longer determines the structure. Models that regress temperature or properties from motif populations must then include the cooling rate as an input or be restricted to the equilibrium liquid. Above about 1000 K, by contrast, snapshots from different cooling rates are statistically exchangeable and can be pooled. The memory-onset temperature is therefore a practical boundary for curating MD training data, and the windowed test can locate it for any dataset with several cooling rates. Errors for MD glass datasets should be reported for held-out runs and held-out compositions, not for held-out snapshots, in line with blocked cross-validation for structured data [33] and with extrapolation-aware validation in materials discovery [35,36]; leakage of this kind is common across ML-based science and is often invisible in the published text [34]. Datasets should therefore publish run identifiers. Unlike composition-based predictions of the critical cooling rate [28], a structure-based cooling-rate meter would need calibration runs at each composition.

### *4.3. Limitations*

Each cooling rate is represented by one run. The classifier test therefore detects the loss of exchangeability between two specific trajectories, and part of that signal may be trajectory-specific: once two runs freeze, they differ in frozen-in fluctuations even at the same rate. The rate-ladder test shows that the glass-state differences are ordered by cooling rate at $Cu_{64}Zr_{36}$ and $Cu_{80}Zr_{20}$ but not at $Cu_{20}Zr_{80}$, and only transiently at $Cu_{36}Zr_{64}$ (Section 3.6); it rests on three runs per composition and on the assumptions stated in Section 2.6. All bootstrap intervals in this work quantify snapshot sampling within the available runs, not variability between runs. Independent replica runs at each rate, for example of $Cu_{64}Zr_{36}$ at $10^{10}$ and $10^{11}$ K $s^{-1}$, are needed to establish the reproducibility of the memory onset and of the onset–kink gap across MD initialisations.

Coverage is an indirect marker of the glass transition, and the dataset holds no energies, volumes or dynamics with which to test it (Section 3.4). The motif populations come from instantaneous configurations, only the 100 most frequent indices are tabulated, and the temperature field is the instantaneous temperature. The interatomic potential and protocol are those of the original simulations [29], and MD cooling rates exceed experimental ones by many orders of magnitude, so absolute onset temperatures will shift for slower cooling. The highest FI share in the dataset (19.7% for $Cu_{64}Zr_{36}$ at $10^{9}$ K $s^{-1}$) comes from a run with a 301-K gap and only 23 glassy snapshots; at the slowest rate of an earlier MD study of $Cu_{64.5}Zr_{35.5}$, nanocrystalline $Cu_2Zr$ grains formed in the glass [21], so whether this value reflects deeper relaxation or incipient crystallisation cannot be decided from motif counts alone. The slowest runs are incomplete, which removes two of the eleven rate pairs. Finally, the $Cu_{30}Zr_{70}$ run at $10^{10}$ K $s^{-1}$ traverses 800–900 K twice and repeats some step numbers, as if two trajectories had been joined (Note S5); it enters no rate comparison, but should be checked before reuse.

## 5. Conclusions

A temperature-resolved classifier test, complemented by a rate-ladder test and a classifier-free divergence analysis, shows when MD-generated Cu–Zr structure starts to remember its cooling rate. With 41 Voronoi-motif features from 21 runs, and runs as the unit of validation:

1. Above about 1000 K, single snapshots carry no information about the cooling rate.
2. Memory switches on between 680 and 860 K; the onsets move by at most 76 K across classifiers, window widths, buffered cross-validation and false-discovery-rate control.

3. For Cu $\leq$ 36 at.% the onset lies close to the coverage kink of the faster-cooled run (within 40 K, or 65 K with buffered cross-validation). For Cu $\geq$ 50 at.% it lies above it, by 36–88 K at $Cu_{50}Zr_{50}$ and $Cu_{80}Zr_{20}$ and by 138–179 K at $Cu_{64}Zr_{36}$, depending on the validation scheme; only the $Cu_{64}Zr_{36}$ gap is resolved under every scheme, and there coverage itself diverges between cooling rates at 845 K without any classifier.
4. Five-fold-rich motifs are the first to diverge at every composition; the full icosahedron is the strongest memory carrier at $Cu_{64}Zr_{36}$ and $Cu_{80}Zr_{20}$, and coverage tracks temperature rather than history.
5. At $Cu_{64}Zr_{36}$ and $Cu_{80}Zr_{20}$ the glass-state differences are ordered by cooling rate across three runs; in Zr-rich glasses they are not, or only transiently.
6. The memory is composition-specific: no model estimates the cooling rate of an unseen composition better than a constant guess, and holding out runs or compositions raises temperature-regression errors up to fourfold.

These conclusions rest on one trajectory per composition and cooling rate; replica simulations are required to establish their reproducibility. The test needs only motif populations and a CPU, and it can be applied to any MD dataset with several cooling rates to decide below which temperature cooling history must enter a structure-based model.

## Declaration of competing interest.

The author declares no known competing financial interests or personal relationships that could have appeared to influence the work reported in this paper.

## Data Availability Statement

The Voronoi-motif dataset analysed here is public [31] at https://github.com/branicio/cu-zr-disorder-motifs.

## Supplementary material.

Supplementary Notes S1–S10, Tables S1–S5 and Figs. S1–S3 are provided in a separate file.

## CRediT authorship contribution statement.

Prashil S. Joshi: Conceptualization, Methodology, Software, Formal analysis, Investigation, Data curation, Visualization, Writing – original draft, Writing – review & editing.

## Declaration of generative AI and AI-assisted technologies.

During the preparation of this work, the author used Claude (Anthropic) in order to draft and edit the manuscript text. After using this tool, the author reviewed and edited the content as needed and takes full responsibility for the content of the published article.

# Appendix A. Supporting figures

Fig. A.1 shows the coverage fits behind the kink temperatures of Section 3.4, Fig. A.2 the checks on snapshot correlation and SMD uncertainty, and Fig. A.3 the robustness of the memory onset to cross-validation design and multiple testing (Section 3.8). The corresponding values are listed in Tables S1 and S2.

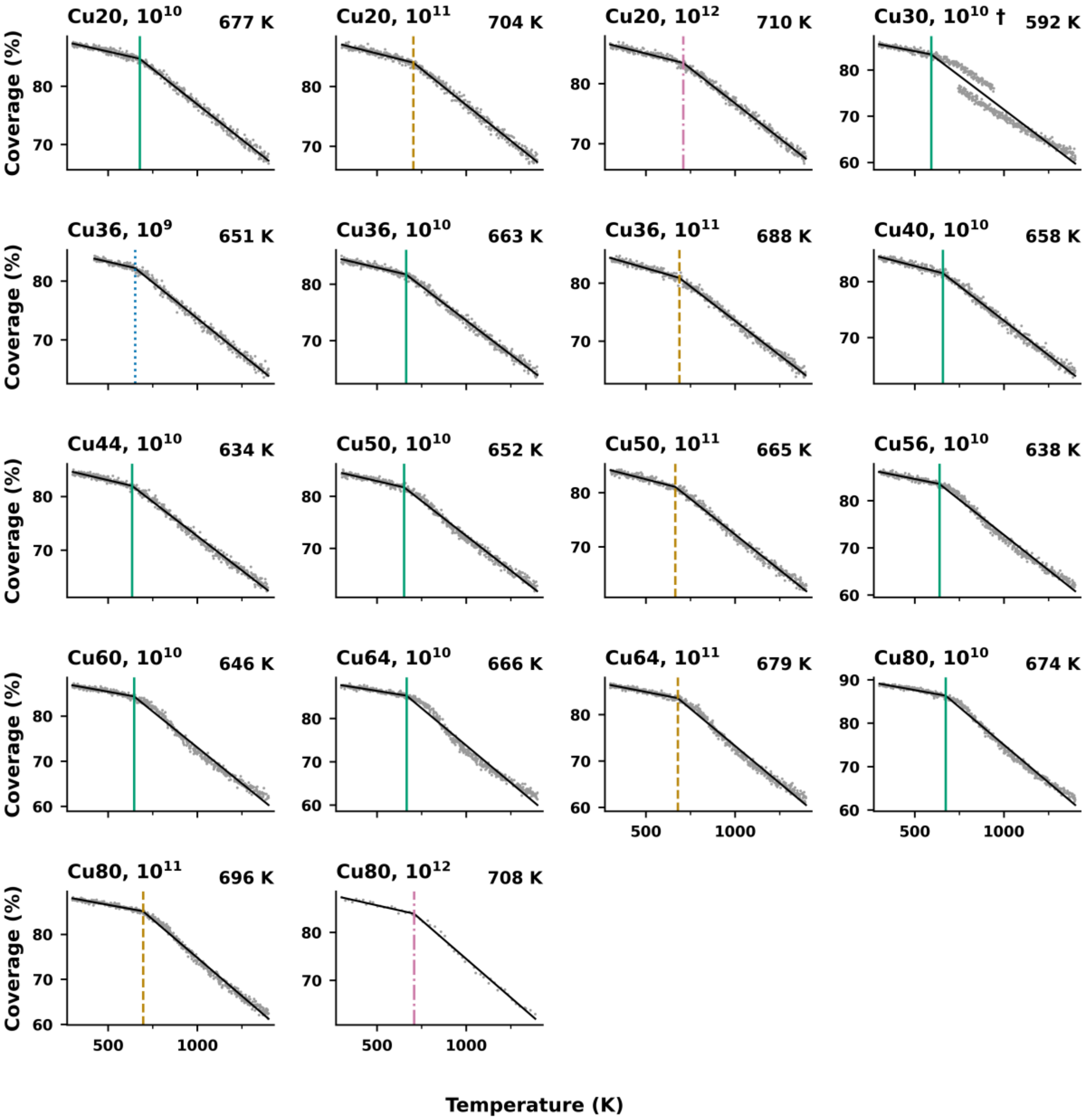

**Fig. A.1.** Two-segment fits behind the structural kink temperatures of Fig. 4. Points: coverage of each snapshot; black line: best continuous two-segment fit over 300–1400 K; vertical line and number: kink temperature, with the line style of the cooling rate as in Fig. 2. Panel titles give the Cu content and cooling rate ($K\ s^{-1}$). †: irregular run, with scatter 3.1 times the median of all runs (Note S5). Not fitted: $Cu_{20}Zr_{80}$ at $10^9\ K\ s^{-1}$ (stops at 649 K), $Cu_{50}Zr_{50}$ at $10^9\ K\ s^{-1}$

(893–1506 K only) and $Cu_{64}Zr_{36}$ at $10^{9}$ K $s^{-1}$ (301-K gap). Kink temperatures and CIs are listed in Table S1.

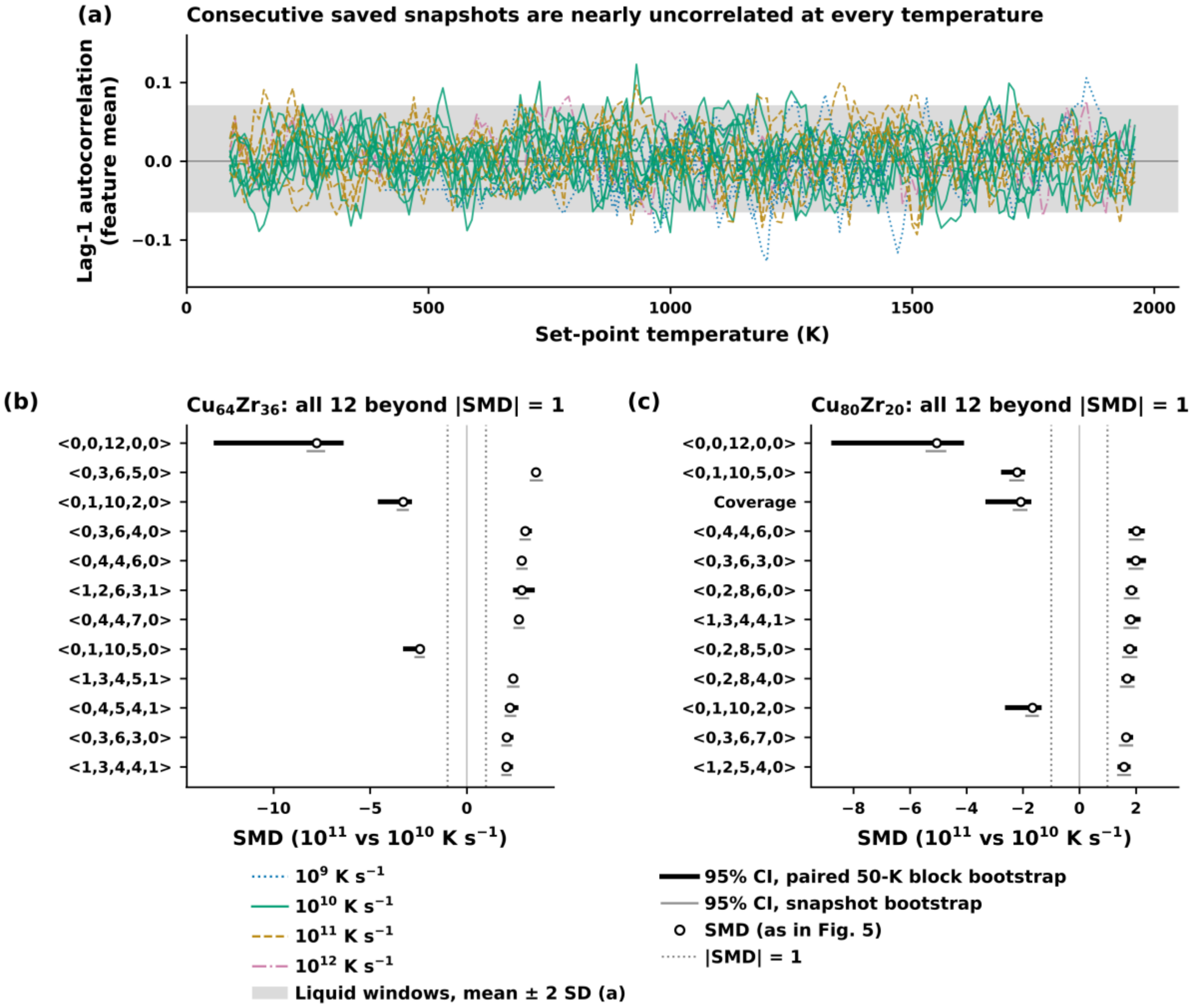

**Fig. A.2.** Sampling checks for the memory analysis (Note S10). (a) Lag-1 autocorrelation between consecutive saved snapshots, averaged over the 41 features after quadratic detrending in 50-K windows and corrected for the white-noise bias of the estimator (−0.125), for every run except the irregular $Cu_{30}Zr_{70}$ run; line colour and style give the cooling rate. Snapshots were put in time order by their MD step numbers; the set-point temperature is a running median of the instantaneous temperature over 21 snapshots. The sparse $Cu_{80}Zr_{20}$ run at $10^{12}$ K $s^{-1}$ has too few snapshots per window. Grey band: mean ± 2 standard deviations of liquid windows (above 1000 K). (b, c) Glass-state SMD ($10^{11}$ vs $10^{10}$ K $s^{-1}$, $T < 500$ K) of the twelve largest memory carriers at $Cu_{64}Zr_{36}$ and $Cu_{80}Zr_{20}$, with 95% intervals from 2000 bootstrap resamples of whole 50-K temperature blocks, the same blocks for both runs (thick bars), and of single snapshots (thin bars). Neither interval covers run-to-run variation.

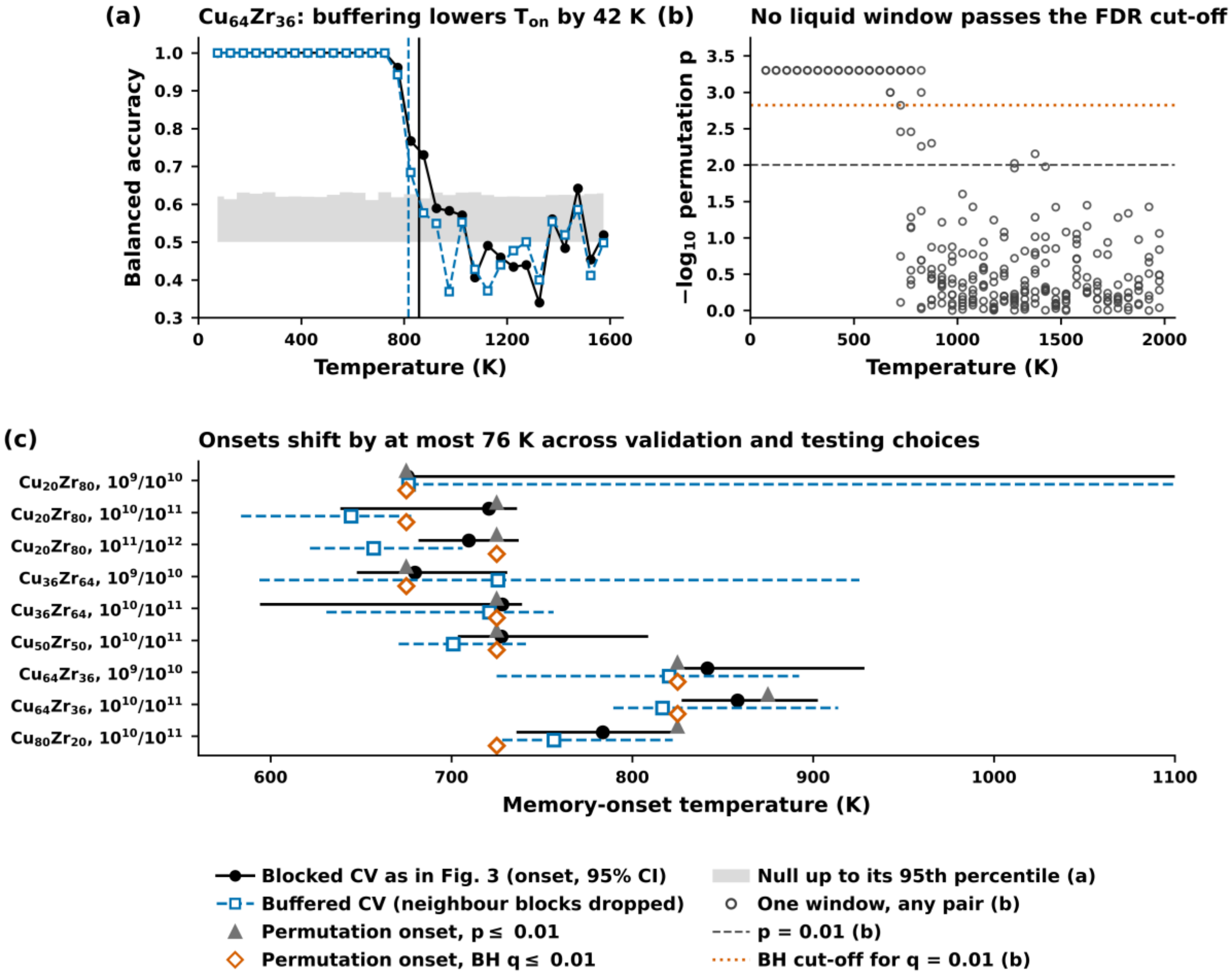

**Fig. A.3.** Robustness of the memory onset to cross-validation design and multiple testing (Note S10). (a) Balanced accuracy for $Cu_{64}Zr_{36}$ ($10^{10}$ vs $10^{11}$ K $s^{-1}$) with blocked cross-validation as in Fig. 3 (filled circles) and buffered cross-validation, in which the two 10-K blocks next to the test block are also left out of training (open squares); vertical lines: the corresponding sigmoid onsets; grey: permutation null up to its 95th percentile (2000 permutations). (b) Permutation p-values of all 312 windows (2000 permutations each; plotted as $-\log_{10} p$); dashed line: $p = 0.01$; dotted line: Benjamini–Hochberg cut-off for $q = 0.01$ ($p \leq 0.0015$). (c) Memory-onset temperatures of each rate pair under four choices: sigmoid onset with blocked (filled circles) and buffered cross-validation (open squares), with bootstrap 95% CIs (bars beyond 1100 K are cut at the axis edge); permutation onset (2000 permutations) with $p \leq 0.01$ (triangles) and with Benjamini–Hochberg $q \leq 0.01$ (diamonds). Values are listed in Table S2.